\documentclass[runningheads]{llncs}
\usepackage[T1]{fontenc}
\usepackage{graphicx}
\usepackage{color}
\usepackage{amsmath}
\usepackage{multirow}
\usepackage{booktabs}
\usepackage{makecell}
\usepackage{todonotes}
\usepackage[section]{placeins}
\usepackage{cleveref}

\begin{document}
\title{Parallel Constraint Solvers in Practice: Non-Linear Scaling and Prediction Barriers}
\titlerunning{Parallel Constraint Solvers in Practice}
%
\author{Alessio Pellegrino\orcidID{0009-0005-3173-2532} \and Jacopo Mauro\orcidID{0000-0002-5285-2868}} 
%
\authorrunning{A. Pellegrino and J. Mauro}
%
\institute{University of Southern Denmark, Odense, Denmark\\
\email{\{alessio,mauro\}@imada.sdu.dk}}
\maketitle              
\begin{abstract}

Modern constraint solvers increasingly exploit multi-core architectures through internal parallel search and diversification. However, additional cores do not necessarily improve performance, and it remains unclear whether the instances that benefit from parallel execution can be identified in advance. We therefore investigate two questions: how do parallel solvers perform relative to their sequential counterparts, and can we predict when running a solver in parallel will improve its performance?

We evaluate four leading parallel solvers with 1, 2, 4, and 8 cores on 1,500 instances from the MiniZinc Challenges from 2012 to 2026. Parallel configurations often improve performance, but a substantial fraction of instances exhibit performance regressions. When using machine learning techniques to predict the benefit of parallelism, we show that the models rely largely on problem-family information and simple measures of instance hardness rather than learning features that generalise across families. Thus, parallel performance is strongly instance- and problem-dependent, and current models cannot reliably select parallel configurations for unseen problem classes. These findings inform the design of modern parallel portfolio solvers, where selecting constituent solvers and allocating cores require accounting for this variability.

\end{abstract}

\section{Introduction}\label{sec:introduction}
Constraint Programming (CP)~\cite{rossi2006handbook} and related combinatorial optimisation technologies, including SAT, SMT, and Mixed-Integer Programming (MIP), enable expressive declarative modelling and effective solving of NP-hard problems arising, among others, in planning, scheduling, routing, and verification. Their continued success is tightly coupled with advances in solver engineering, such as increasingly strong propagation, learning mechanisms like Lazy Clause Generation, and sophisticated search heuristics. In parallel, commodity hardware has shifted decisively towards multi-core architectures and large shared-memory machines, making parallelism the default execution environment. As a result, parallel constraint solvers are now widely deployed in both academic and industrial settings, and parallel configurations are often assumed to be strictly better than their sequential counterparts \cite{mzn-challenge,amadini2016extensive}.

Portfolio approaches~\cite{kotthoff2016algorithm} have long been a major driver of robust performance in the SAT, Planning and CP communities, exploiting solver complementarity by running different solvers sequentially or in parallel. Yet, existing portfolio techniques have largely been designed under the assumption that constituent solvers are sequential and can be scheduled without accounting for internal parallelism. This creates a growing mismatch with the state of the art since modern solvers increasingly embed parallelism. We argue that, to push the boundaries of portfolio solving and obtain better overall solvers, it is increasingly necessary to understand the performance of parallel solvers and how to exploit them effectively. Doing so raises new challenges, including how many cores to allocate to each solver, how many solvers to run concurrently, and how interference affects the net benefit of parallel execution. Running solvers in parallel on the same machine indeed makes them slower, as shown in various portfolio experiments~\cite{DBLP:conf/aaai/KashgaraniK21,DBLP:conf/lion/YunE12,DBLP:conf/sat/AignerBKNP13}.

In this paper, we take a first step toward understanding these challenges through an empirical study of parallel constraint solvers and portfolio strategies on instances from the MiniZinc Challenges~\cite{DBLP:journals/constraints/StuckeyBF10}, i.e., an annual international competition where researchers and developers compare CP solvers. We evaluate freely available solvers under varying core counts (1, 2, 4, and 8 cores) and analyse their behaviour under the MiniZinc Challenge scoring procedure~\cite{minizinc_challenge_rules}. Our investigation is guided by two Research Questions: \textbf{(RQ1)} How do parallel solvers perform with respect to their sequential counterparts? and \textbf{(RQ2)} Can we predict when running a solver in parallel will improve performance?

Our experiments reveal several insights that are directly relevant to both solver engineering and portfolio research. First, parallel speedups are far from monotone: additional cores frequently yield suboptimal gains and cause regressions on a substantial fraction of instances. Choco and OR-Tools exploit additional cores more effectively, whereas Gecode and Gurobi exhibit more stable but smaller gains. Repeated executions confirm that the aggregate results are qualitatively stable, although parallel search increases run-to-run variability in optimality outcomes. Second, classification models predict whether parallel execution is beneficial with 70--74\% accuracy when instances from the same problem families occur in the training and test sets, while regression models perform substantially worse. When entire problem families are held out, classification accuracy falls just above the majority classifier (accuracy of approximately 58\%). Further analysis shows that the models largely recover problem-family information or use instance hardness as a proxy, and simple family-based heuristics account for much of their predictive performance. These findings show that modern parallel portfolio solvers must account for solver-specific scaling and variability when allocating cores, while robust allocation on unseen problem classes remains an open challenge.

\paragraph*{Contributions.}

This work makes the following contributions to research on parallel constraint solving and portfolio methods:
\begin{itemize}
    \item A large-scale comparison of sequential and parallel configurations of four solvers on 1,500 MiniZinc Challenge instances from 196 problems.
    \item An analysis of parallel speedups, performance regressions, and run-to-run variability across 1, 2, 4, and 8 cores.
    \item A systematic assessment of the predictability of parallel gains, comparing classification and regression formulations, feature representations, learning methods, data-augmentation strategies, and evaluation splits.
\end{itemize}
For reproducibility porpuses, we made our code and data publicly available on a Git repository.\footnote{\url{https://gitlab.sdu.dk/alessio/parallel-analysis}}

The rest of the paper is organised as follows. Section \ref{sec:background} reviews background and related works. Section \ref{sec:rq1} answers RQ1 by evaluating the effectiveness of parallel solvers. Section \ref{sec:rq2} answers RQ2 by studying whether performance gains from parallelism can be predicted from instance features. We conclude in Section \ref{sec:conclusions} by discussing implications and outlining challenges for portfolio design. 

\section{Background and Related Work}\label{sec:background}

In this section, we review constraint-solving and portfolio techniques and introduce the MiniZinc Challenge setting used in our evaluation.

\paragraph*{Constraint Programming and CP Solvers}
Constraint programming~\cite{rossi2006handbook} is a paradigm for solving combinatorial problems by expressing them in terms of variables, domains, and constraints. Constraints can take different forms, including binary and integer constraints, as well as constraints that define relations over multiple variables or arrays of variables. Once a problem has been formalised as a constraint model, a solver searches for a solution using techniques such as constraint propagation~\cite{bessiere2006constraint}, branch and bound~\cite{boyd2007branch}, and CDCL~\cite{marques2009conflict}. Because constraint problems are often NP-hard~\cite{Papadimitriou_book}, solving them can require substantial computation. Many parallel extensions have therefore been proposed to improve solvers' search capabilities. These extensions mainly follow two approaches: (i) parallelising the internal search strategy of a single solver, for example through job splitting, and (ii) running multiple solvers concurrently, each with its own search strategy, as a portfolio~\cite{paper_amai}.


For the former technique, the possible parallel extensions depend on the underlying solving strategy. For constraint propagation solvers, an extensive literature review has been proposed by \cite{gent2018review}. For branch-and-bound algorithms we instead refer the reader to \cite{crainic2006parallel,vu2016parallel}, while for SAT solving techniques, including CDCL, we refer the reader to \cite{martins2012overview}.

As far as the portfolio solvers are concerned, they are often the go-to solution for competitive solving challenges where NP-hard problems have to be solved as quickly as possible. For example, the SAT portfolio solvers SATZilla~\cite{satzilla}, 3S~\cite{kadioglu2011algorithm} and CSHC~\cite{malitsky2013algorithm} won gold medals in the Boolean satisfaction competitions, the planners ArvandHerd~\cite{arvandherd} and IBaCoP~\cite{ibacop} won the planning competitions, and CPHydra~\cite{DBLP:books/daglib/p/BridgeOO12} and \emph{sunny-cp} \cite{sunnycp2} won medals in CP competitions. 

Portfolio solvers use multiple solvers to leverage their complementary strengths. The algorithm selection process to decide which solver in the portfolio to run can be static, in which case a schedule of algorithms is selected to run for a predetermined amount of time to maximise the number of solved instances. The algorithm selection process can also be dynamic (or per-instance). In this case, the portfolio solver decides the algorithm to run for each individual instance, and often the choice is made by a machine learning model \cite{kerschke2019automated}.

Non-linear scaling with increasing core counts has already been documented in neighbouring communities such as SAT \cite{DBLP:conf/sat/AignerBKNP13,DBLP:conf/cp/MalitskySSS12} and Mixed-Integer Programming \cite{DBLP:journals/mp/RalphsLS03,vu2016parallel}, whereas analogous systematic studies are largely missing for general CP, where solvers and solving architectures are substantially more heterogeneous. Only recent attempts \cite{DBLP:conf/aaai/KashgaraniK21,DBLP:conf/ecai/KashgaraniK23} have started to address the problem of algorithm selection for sequential solvers based on actual concurrent multi-core execution performance.

\paragraph*{MiniZinc and the MiniZinc Challenge}
There are many languages for writing CP models, of which the most popular are MiniZinc \cite{nethercote2007minizinc}, CPMpy \cite{guns2019increasing} and Essence \cite{frisch2007design}. 
The MiniZinc language in particular offers a powerful and expressive programming interface that can then be compiled to FlatZinc, i.e., a middle-level modelling language that is machine-readable. Many constraint solvers now implement a FlatZinc interface to solve problems written in those languages. 

Every year, the MiniZinc Challenge is organised to assess the best solvers that support the MiniZinc/FlatZinc language~\cite{DBLP:journals/constraints/StuckeyBF10}. The challenge consists of 100 instances from different problems (usually 20 problems with 5 instances each).
Solvers are scored based on a Borda-count-style pairwise comparison performed independently on each instance: each instance acts as a voter that ranks solvers by comparing every solver against every other solver. For each pairwise comparison, a solver $s$ receives one point if its result is strictly better than the other solver's result $s'$, and zero points if it is strictly worse; if the two results are indistinguishable, the point is split between them based on the ratio between the solving time of $s$ and the combined solving times ($\frac{t_{s'}}{t_s + t_{s'}}$). For satisfaction problems, a result is better if it solves the instance when the other solver does not; for optimisation problems, a result is better if it solves the instance when the other solver does not, proves optimality when the other does not, or returns a strictly better objective value. The overall score of a solver is obtained by summing these pairwise points over all other solvers and all instances.

\section{RQ1: How do Parallel Solvers Perform with Respect to their Sequential Counterparts?}\label{sec:rq1}
In this section, we answer RQ1 by comparing the performance of sequential and parallel solver configurations across different core counts.
We ran all instances from the MiniZinc Challenges from 2012 to 2026, for a total of 1500 instances from 196 different problems\footnote{We treat repeated MiniZinc models and models that differ only in minor ways as the same problem. More precisely, we group two models under the same problem when their instances can be exchanged without requiring changes to either model.}. In total, there were 137 minimisation problems, 35 maximisation problems and 24 satisfaction problems.

We selected the solvers in two stages. First, we considered all the freely available and medal-winning solvers from the last three years of the parallel track of the MiniZinc Challenge, selecting OR-Tools and Choco.\footnote{The silver-medal PicatSAT is a sequential solver, while the 2025 bronze-medal iZplus is not publicly available.} We then considered adding the parallel solver having the highest marginal contribution in the last MiniZinc Challenge, adding to the selection Gurobi and Gecode.\footnote{Further details about marginal contribution are provided in Appendix~\ref{sec:marginal_contribution}.}

The four selected solvers are therefore: (i) \textbf{OR-Tools}~\cite{ortools}, a portfolio solver developed by Google that has consistently won the parallel track since 2013; (ii) \textbf{Gecode}~\cite{schulte2010modeling}, a constraint solver with competitive performance across several problems; (iii) \textbf{Gurobi}~\cite{achterberg2019s}, a commercial MILP solver that routinely ranks among the top-performing solvers; and (iv) \textbf{Choco}~\cite{choco}, an open-source Java-based constraint programming solver. Overall, these solvers represent also the best lazy-constraint, standard CP, and MILP solvers in the MiniZinc Challenge.

To compare the performance of each solver when scaling the cores, we ran each instance on each solver with 1, 2, 4 and 8 cores. Each solver ran for a maximum of 40 minutes on each instance (double the time limit from the competitions) on a machine equipped with 8 vCPU AMD EPYC 9535 cores and 24 GB of RAM.  

Before presenting the results, we will comment on execution errors and solver variability.

\begin{table}[t]
\centering
\small
\setlength{\tabcolsep}{3.5pt}
\begin{tabular}{|l|cccc|cccc|cccc|}
\hline
solver & \multicolumn{4}{c|}{Memory Out} & \multicolumn{4}{c|}{Wrong Solution} & \multicolumn{4}{c|}{Internal Error} \\
\cline{1-13}
cores & 1 & 2 & 4 & 8 & 1 & 2 & 4 & 8 & 1 & 2 & 4 & 8 \\
\hline
Gurobi & 42 & 44 & 53 & 62 & 16 & 12 & 13 & 14 & 5 & 5 & 5 & 5 \\
OR-Tools & 3 & 3 & 7 & 9 & 0 & 0 & 0 & 0 & 3 & 0 & 0 & 0 \\
Choco & 11 & 19 & 30 & 43 & 3 & 2 & 3 & 4 & 6 & 6 & 6 & 6 \\
Gecode & 9 & 11 & 10 & 16 & 0 & 0 & 0 & 0 & 5 & 6 & 9 & 5 \\
\hline
\end{tabular}
\vspace{2mm}
\caption{Execution errors for each solver for each number of cores.}
\label{tab:execution_errors}
\end{table}

\paragraph*{Errors.}
Across all instances, MiniZinc failed to compile the instance in 12 cases. In Table \ref{tab:execution_errors}, we show instead the execution errors for each solver for each number of cores. We divide the errors into three categories: Memory Out, where the solver exceeds the memory limit; Wrong Solution, where the solver reported a wrong solution; and Internal Error, where the solver encounters a crash or runtime error during execution. Among the solvers, OR-Tools is the most consistent and has the fewest errors, while Gurobi is the solver with the highest number of memory outs and reported the highest number of wrong solutions, especially regarding optimality and bounds. Gurobi solution errors are usually due to overflows for instances with variables with large domains. Choco encounters Wrong Solution errors primarily due to false unsatisfiability claims (e.g., on \texttt{largescheduling}) and constraint violations from 32-bit integer overflows. In addition, Choco registers 6 Internal Errors across all core counts due to unhandled Java runtime exceptions (including 32-bit integer parsing overflows, propagator array index bounds exceptions, and variable domains exceeding allowed capacity), which cause immediate termination without emitting a solution.

These findings are also relevant to portfolio construction, where errors in constituent solvers are often overlooked, especially in the MiniZinc Challenge, which, unlike SAT competitions, does not automatically exclude a solver for returning an incorrect solution on an individual instance.

\paragraph*{Solver Execution Variability}
To assess the variability of solver runs, following the practice of repeating runs three times (e.g., Janota et al. ~\cite{janota2015algorithms}), we ran a subset of the instances (viz. 2025 and 2026 competition instances), three times for each configuration.
Overall, the solvers exhibited high qualitative stability across all three independent runs: optimality status agreed across all three runs in 98.28\% of instances (with pairwise agreements averaging 98.85\%, mean Cohen's $\kappa = 0.977$)~\cite{cohen1960coefficient}. The remaining objective variations (averaging $13.74\%$ pairwise) occurred exclusively when divergent heuristic incumbent discovery caused a solver to time out or exceed memory in one of the runs. Runtime rankings were preserved across runs (pairwise Spearman $\rho = 0.983$~\cite{spearman1961proof}, Pearson $r = 0.927$~\cite{pearson1896vii} on mutually optimal instances; PAR2 correlation $\rho \ge 0.987$), with a median absolute pairwise shift of $0.93$ seconds.
Interestingly, parallel search non-determinism introduced measurable variance: the optimality flip rate across all three runs (the percentage of instances for which at least one execution returned a different optimality outcome) rose from $0.62\%$ on a single core to $1.75\%$-$2.62\%$ under multi-threaded execution (2-8 cores).\footnote{For space reasons, cactus plots for all the configurations and solvers are deferred to Appendix~\ref{sec:cactus_plots}, while comprehensive reproducibility results across all runs are presented in Appendix~\ref{sec:appendix_reproducibility}.}

\subsection{Solver Results}

\begin{table}[tbp]
\centering
\small
\resizebox{\textwidth}{!}{%
\begin{tabular}{|l|c|c|c||c|ccc|cc|}
\hline
\multirow{2}{*}{\textbf{Solver}} & \multirow{2}{*}{\textbf{Cores}} & \textbf{Seq.} & \textbf{Par.} & \textbf{Equal} & \multicolumn{3}{c|}{\textbf{Hardness When Equal}} & \multicolumn{2}{c|}{\textbf{Score When Equal}} \\
 & & \textbf{Better} & \textbf{Better} & \textbf{Total} & $<20$s & Timeout & $\ge20$s Ties & Score 0.0 & Score 0.5 \\
\hline
\multirow{3}{*}{Choco} 
 & 2 & 395 & 766 & 296 & 174 (58.8\%) & 115 (38.9\%) & 7 (2.4\%) & 115 & 181 \\
 & 4 & 361 & 834 & 250 & 144 (57.6\%) & 99 (39.6\%)  & 7 (2.8\%) & 99  & 151 \\
 & 8 & 374 & 873 & 186 & 94 (50.5\%)  & 85 (45.7\%)  & 7 (3.8\%) & 85  & 101 \\
\hline
\multirow{3}{*}{OR-Tools} 
 & 2 & 347 & 683 & 451 & 424 (94.0\%) & 21 (4.7\%) & 6 (1.3\%) & 21 & 430 \\
 & 4 & 185 & 883 & 410 & 385 (93.9\%) & 18 (4.4\%) & 7 (1.7\%) & 18 & 392 \\
 & 8 & 87  & 980 & 409 & 389 (95.1\%) & 13 (3.2\%) & 7 (1.7\%) & 13 & 396 \\
\hline
\multirow{3}{*}{Gecode} 
 & 2 & 145 & 586 & 737 & 133 (18.0\%) & 598 (81.1\%) & 6 (0.8\%) & 331 & 406 \\
 & 4 & 126 & 704 & 636 & 123 (19.3\%) & 505 (79.4\%) & 8 (1.3\%) & 307 & 329 \\
 & 8 & 157 & 726 & 581 & 113 (19.4\%) & 462 (79.5\%) & 6 (1.0\%) & 305 & 276 \\
\hline
\multirow{3}{*}{Gurobi} 
 & 2 & 283 & 651 & 472 & 345 (73.1\%) & 116 (24.6\%) & 11 (2.3\%) & 116 & 356 \\
 & 4 & 198 & 760 & 439 & 324 (73.8\%) & 109 (24.8\%) & 6 (1.4\%) & 109 & 330 \\
 & 8 & 162 & 800 & 424 & 309 (72.9\%) & 109 (25.7\%) & 6 (1.4\%) & 109 & 315 \\
\hline
\end{tabular}%
}
\caption{Score comparisons of the parallel configurations versus the sequential solver using the Borda count score. For instances where the two configurations performed equally, we break down the results by instance hardness ($<20$s, Timeout, or $\ge20$s) and MiniZinc score. Scores are computed by rouding the execution time down to the second.}
\label{tab:borda_combined}
\end{table}

\begin{figure}[!htbp]
\centering
\includegraphics[width=\textwidth,height=0.75\textheight,keepaspectratio]{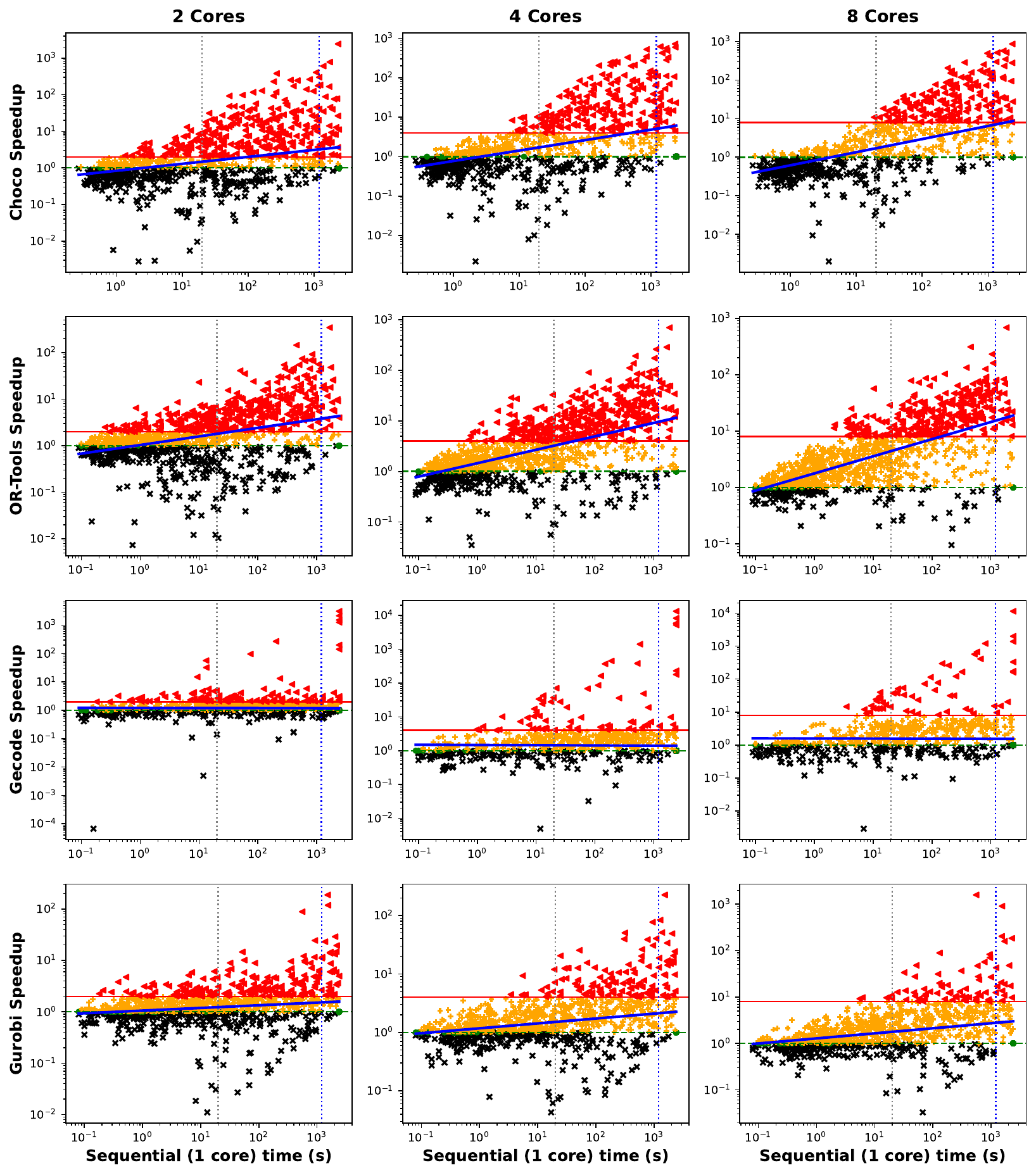}
\caption{Comparison of sequential (1 core) versus parallel execution time (2, 4, and 8 cores) for Choco (row 1), OR-Tools (row 2), Gecode (row 3), and Gurobi (row 4) on instances where both configurations reached identical objective values and optimality status. Both axes are on a logarithmic scale, plotting speedup ($t_{\text{seq}} / t_{\text{par}}$) against sequential runtime in seconds. Markers denote performance categories: black crosses ($\times$) represent negative speedup ($< 1\times$), green circles ($\circ$) represent equal runtime ($= 1\times$), orange pluses ($+$) denote sublinear speedup ($1\times < \text{speedup} < C$), and red triangles denote linear or superlinear speedup ($\ge C$, where $C \in \{2, 4, 8\}$ is the core count). Reference lines indicate no speedup ($y = 1$, green dashed), ideal linear speedup ($y = C$, red solid), the $20$s instance threshold (grey dotted), and the $1200$s instance threshold (blue dotted). The solid blue line displays the log-log linear regression trend. For larger, individual versions of these plots detailing each solver and core configuration, see \cref{sec:detailed_speedup_plots}.
}
\label{fig:solvers_speedup_comparison}
\end{figure}
Given the low variability of executions, we ran each of the instances of the full benchmark only once to reduce computational cost (which already required $57520$ cpu-hours to complete a single run). Here, for consistency, we present the analyses based on a single run per instance and configuration also for the 2025 and 2026 competition instances.
Moreover, to isolate the effect of parallelisation, we excluded instances for which any configuration under comparison failed to produce a valid solution (c.f. Table~\ref{tab:execution_errors}).


We compute the improvement of the parallel solvers over the sequential counterpart using the Borda count score the same way as in the MiniZinc Challenge\footnote{\url{https://www.minizinc.org/challenge/2026/rules/}}. Table \ref{tab:borda_combined} summarises the results. In general, we can see that sequential solvers perform better than their parallel counterparts in a substantial portion of the instances and, while this number decreases as we increase the number of cores available to the parallel solver, the number of instances where the sequential solver performs better remains consistently high. The same can be said for instances where the two configurations perform equally well. 

Since a sizable portion of the instances have an equal score when solvers run in parallel and sequential configurations, we further break down these ties in the right half of Table \ref{tab:borda_combined}. We compare the execution time for each solver when the sequential and parallel configurations reached the same Borda score. We split the equal instances into three categories:  below 20 seconds, Timeout (for which both solvers timed out) and $\ge 20$ seconds (for which the solving time is between 20 seconds and 2400 seconds and the two configurations achieved the same optimisation value). We further split the results into two subsections: score 0.0 and score 0.5 for instances that were not solved at all and instances for which both configurations got the same best optimisation value, respectively. As expected, the vast majority of the equal scores lie on the easy and timeout instances, and only a small portion of ties are on harder instances.

Figure \ref{fig:solvers_speedup_comparison} shows the speedup achieved by the parallel configurations compared to the sequential one for each solver when both configurations reached the same optimisation value. The solvers present two distinct behaviours: for Choco and OR-Tools, the difficulty of the instance is directly correlated with the speedup achieved by the parallel configuration, with larger speedups on harder instances. In contrast, for Gecode and Gurobi, the speedups are not correlated with the difficulty of the instance, and both solvers show a flatter speedup curve. This is also demonstrated by the regression line fitted using the sequential solver time as the variable and the speedup as the target.

In summary, to answer RQ1, our results show suboptimal speedups for parallel solvers with respect to their sequential counterparts across all solvers and all configurations. Some solvers, namely Choco and OR-Tools, are able to better exploit parallelism but still present significant degradation in performance on a relevant portion of the instances, independently of their difficulty. Gurobi and Gecode present a more stable performance across all configurations and are less able to exploit the parallel cores available.

We believe the reason why solvers like Gecode and Gurobi present lower performance is due to the way they implement parallel search, which, to the best of our knowledge, relies on work stealing and search splitting techniques. On the other hand, OR-Tools implements a portfolio strategy which may drastically alter the solution trajectory. Similarly, Choco uses a different search heuristic for each core, effectively building a portfolio solver too.

\section{RQ2: Can we predict when running a solver in parallel will improve the performance?}\label{sec:rq2}
In this section, we answer RQ2 by evaluating whether machine learning models can predict when parallel execution will outperform sequential execution.

We train classification and regression models using different feature sets and data augmentation techniques and evaluate them under two five-fold cross-validation settings. The \emph{standard split}\footnote{\url{https://scikit-learn.org/stable/modules/generated/sklearn.model\_selection.StratifiedKFold.html}} stratifies instances by class but allows instances from the same problem to occur in both the training and test sets. The \emph{problem split}\footnote{\url{https://scikit-learn.org/stable/modules/generated/sklearn.model\_selection.StratifiedGroupKFold.html}} instead groups instances by problem, ensuring that each problem appears in a test fold exactly once and never occurs in the corresponding training set.
We define the classification label for an instance as positive if the parallel solver scores strictly better than the sequential model on the Borda count minizinc score, while the regression label is the difference between the parallel and sequential Borda count minizinc scores (positive if the parallel score is higher, negative if it is lower, and 0 if they are the same). 
We report the mean and standard deviation of each evaluation metric and compare performance with the majority-class baseline. 

For features, we tested three diverse feature sets: (i) \texttt{Fzn2Feat}~\cite{amadini2014enhanced}, the standard set of features for CP problems extracted from the instance  (ii) \texttt{Zinc2Wl} \cite{pellegrino2026using}, a set of features automatically extracted from the graph representation of the instance, and (iii) \texttt{Encoder}, the embedding of the instance produced by the Gemini language model as done in \cite{szeider2026algorithm}. 

To increase the amount of training data and investigate whether parallel-scaling patterns transfer across solvers or core counts, we considered two data-augmentation strategies. In the \emph{same-cores} strategy, we pool the data for all four solvers at a fixed parallel core count. Each problem instance therefore contributes four samples, one per solver, and a one-hot-encoded solver identifier is added to the feature vector. This allows a single model to learn scaling patterns shared across solvers while still conditioning its prediction on the solver being evaluated. In the \emph{same-solver} strategy, we instead pool the data for the 2-, 4-, and 8-core configurations of a fixed solver. Each instance contributes three samples, one per parallel core count, and a one-hot-encoded core-count identifier is added to the feature vector. This allows the model to share information across core counts while learning how the benefit of parallelism changes as more cores are allocated to a particular solver. To make sure no data leakage occurs, we force instances to be either in the train or test set and no configuration of the same instance (i.e. with a different solver for the \emph{same-cores} strategy or with a different number of cores for the \emph{same-solver} strategy) appears in both.

Finally, we used two approaches to train the models: (i) SMAC~\cite{smac}, a hyperparameter-tuning library based on Bayesian optimisation, to select a model and its hyperparameters from a portfolio comprising support vector machines, random forests, histogram-based gradient boosting models, and multi-layer perceptrons (see Appendix~\ref{sec:hyperparameters} for the complete search space and tuning procedure); and (ii) TabICL~\cite{qu2026tabiclv2}, a tabular foundation model.
TabICL was trained only with \texttt{Fzn2Feat} and \texttt{Zinc2Wl} features as the \texttt{Encoder} features have 3000 elements each and paired with the tabular foundation model they could not fit in memory.

\subsection{Predictive Performance of The Classifiers}
\begin{figure}[!tbp]
    \centering
    \includegraphics[width=.8\textwidth]{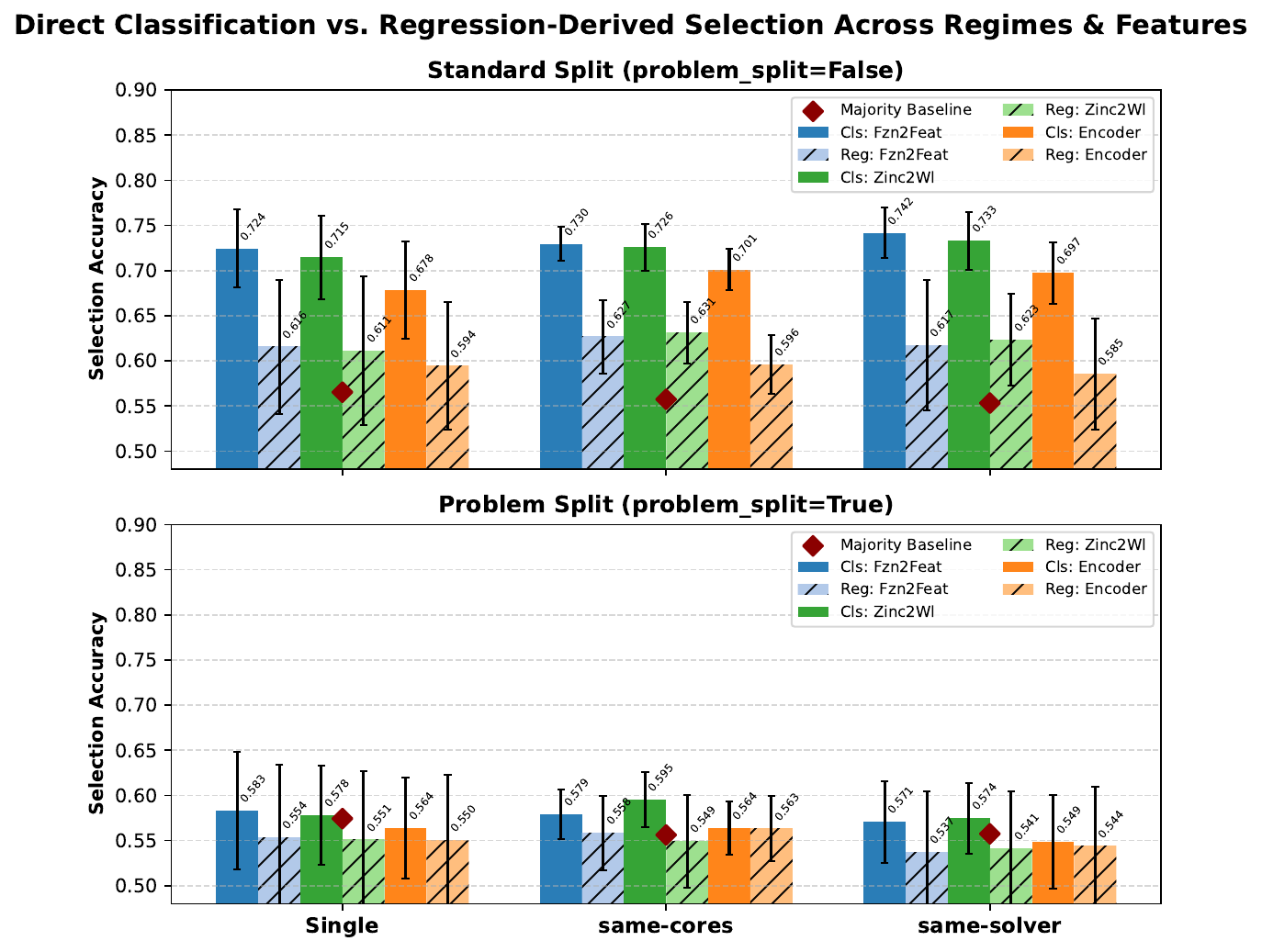}
    \caption{Comparison of the mean selection accuracies of the best classification and regression models for each combination of data augmentation technique and feature set, using the standard split (top) and the problem split (bottom). We only compare the SMAC-optimised models' performance. Error bars denote $\pm 1$ standard deviation across the 5 cross-validation folds.}
    \label{fig:classification_vs_regression}
\end{figure}

We first start by comparing classification and regression models. Figure \ref{fig:classification_vs_regression} reports the mean accuracy for each model aggregated by data augmentation type (single, same-cores and same-solver), by feature set (Fzn2Feat, Zinc2Wl and Encoder) and task type (classification, regression). It is immediately clear that classification models perform much better than regression models, and this is true for each combination of data augmentation technique and feature set.

\begin{figure}[!htbp]
    \centering
    \includegraphics[width=.85\textwidth]{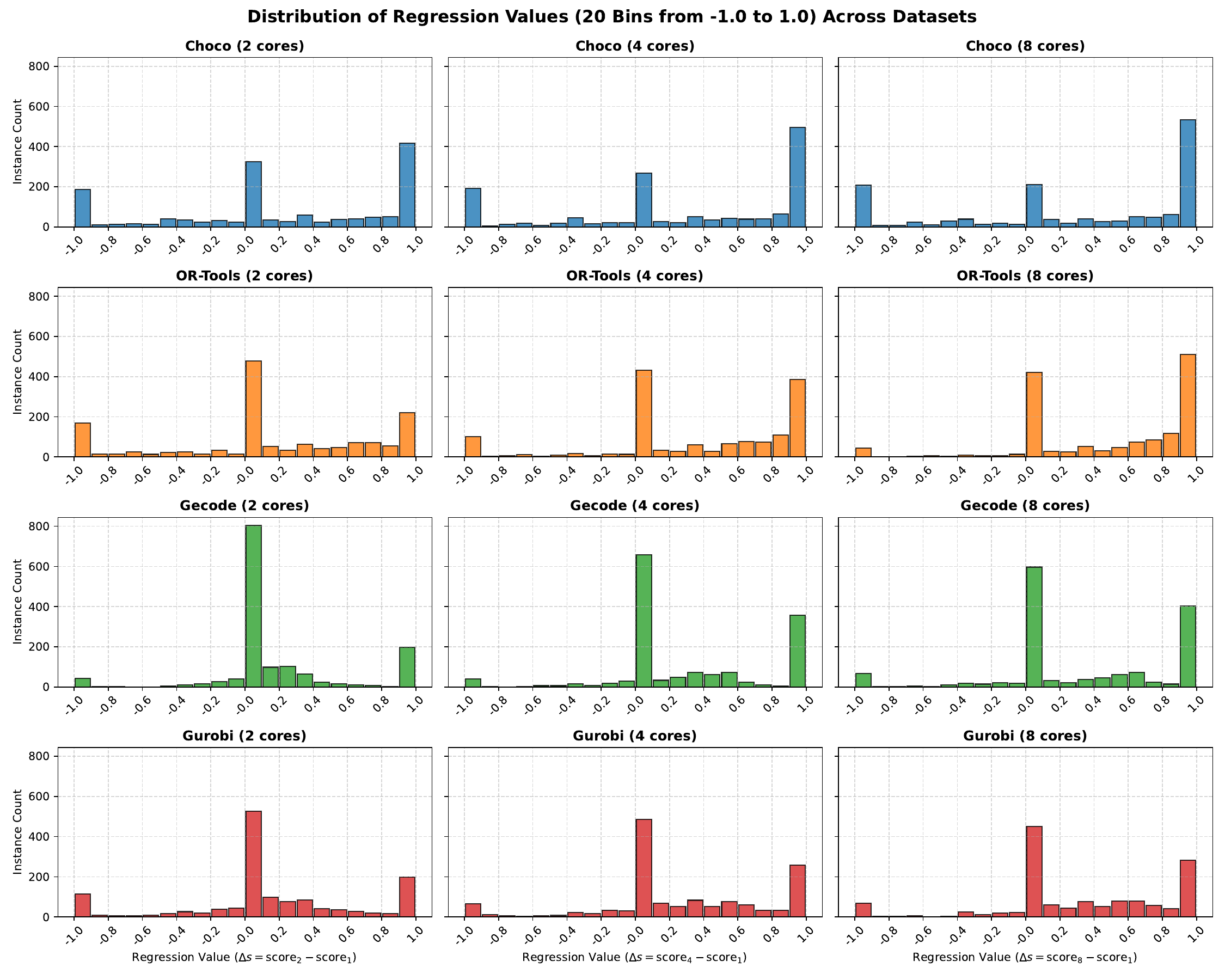}
    \caption{Distribution of regression values (20 bins from -1.0 to 1.0) across datasets for each solver}
    \label{fig:regression_distribution}
\end{figure}

To explain the discrepancy in the results, we divided the regression values into 20 bins ranging between -1 and 1 with a step of 0.1. The plotted bins can be seen in Figure \ref{fig:regression_distribution}. As we can see, the vast majority of the values are clustered into three bins: -1, 0 and 1, making the regression task very imbalanced and thus making regression models unfit for the task. Having seen this collapse in three distinct categories, one may wonder what happens when, instead of predicting a binary class, the models are trained on predicting three classes (-1, 0, 1). We explore this possibility in Appendix \ref{sec:three_way_ablation}.

\begin{figure}[htbp]
    \centering
    \includegraphics[width=.8\textwidth]{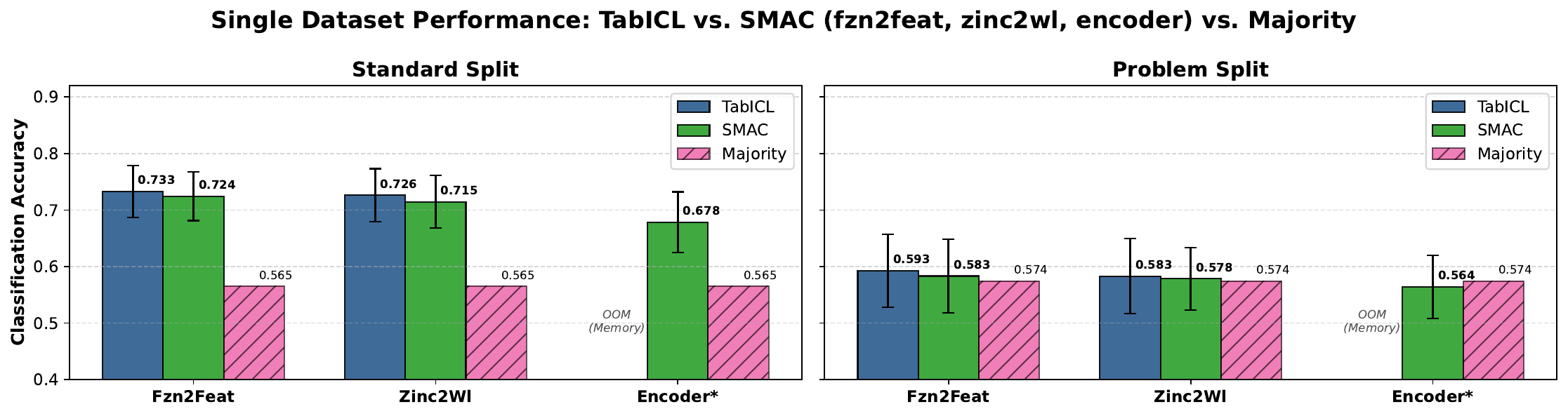}
    \includegraphics[width=.8\textwidth]{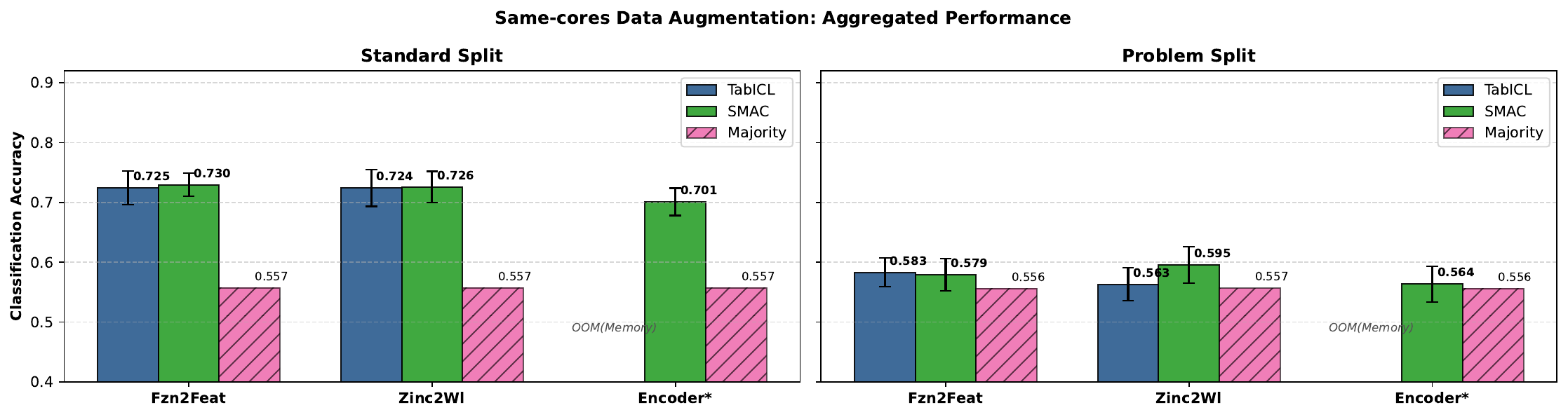}
    \includegraphics[width=.8\textwidth]{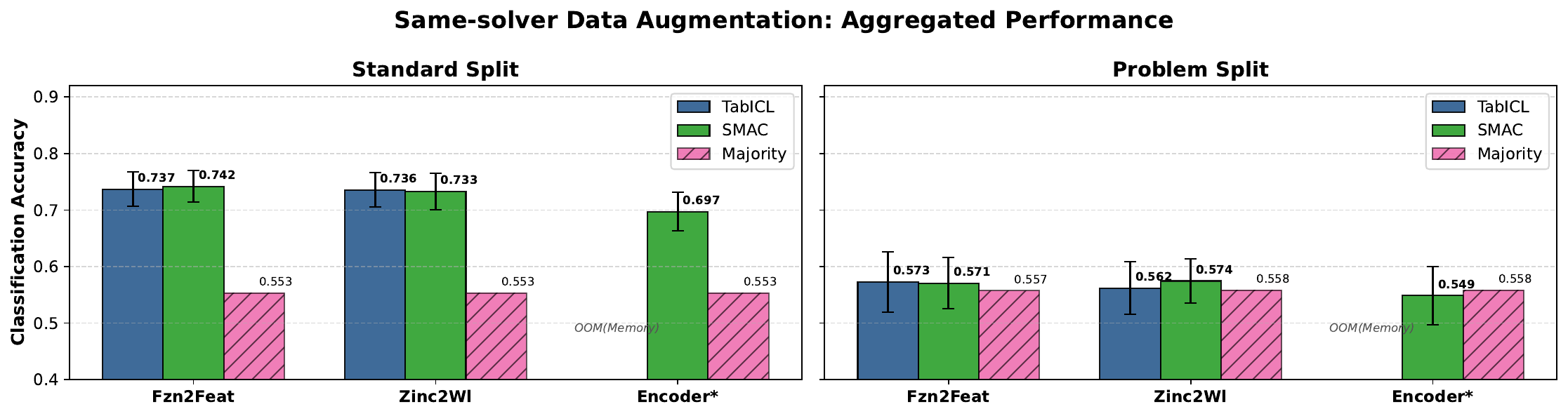}
    \caption{Comparison of accuracy performance divided by data augmentation strategy: Single (top), same-cores (centre) and same-solver (bottom). For each strategy, we present results for the standard split (left) and the problem split (right). We show results aggregated across feature sets and training strategies (SMAC vs TabICL). The asterisk on Encoder* indicates that TabICL was omitted for Encoder features due to memory constraints (Section~\ref{sec:rq2}). Error bars denote $\pm 1$ standard deviation across the 5 cross-validation folds.}
    \label{fig:aggregated_performance}
\end{figure}

Since regression models are performing worse than classification models, in the following we focus on classification models only. Figure \ref{fig:aggregated_performance} presents the result aggregated by features, data augmentation strategies and data split.\footnote{For space reasons, individual results of the various models are in \cref{sec:individual_model_results}.}
A clear pattern emerges: no matter the feature set, training strategy or data augmentation methodology, the performance of the classification models is always similar, with an accuracy of around 70\% to 74\% (mean $71.90\% \pm 4.54\%$) for the standard split and just above, if not a bit below, the majority classifier accuracy ($57.66\% \pm 5.58\%$) for the problem split. 

\paragraph{Why all standard split models perform the same.}
To understand why the standard split models plateau at nearly identical performance levels, we hypothesised that the models were simply exploiting structural problem-family boundaries rather than learning generalised instance-level hardness features. Because models in the standard split evaluate instances whose sibling instances (i.e., from the same problem family) were present in the training set, we designed a simple \textit{Leave-One-Out (LOO)} consistency baseline. For any given test instance, this baseline simply predicts the majority label of all other instances belonging to the exact same problem family.
Aggregating all datasets and data augmentation strategies, this naive baseline achieves an accuracy of $67.68\% \pm 3.57\%$, which is close to the $70.88\% \pm 4.61\%$ average of the ML models.

To test if the ML models were mimicking this baseline, we computed the Jaccard Index~\cite{jaccard1901etude}, Cohen's Kappa ($\kappa$), and Pearson's $r$ correlation across all predictions. The Jaccard Index averaged 0.60 for single models and 0.65 for same-solver models, with Pearson correlations reliably matching. Furthermore, we applied Nadeau and Bengio's corrected resampled t-test~\cite{nadeau1999inference} to account for cross-validation variance underestimation. The results showed that out of the 95 evaluated models across all strategies, more than half (52 models) were not statistically significantly different from the simple LOO baseline ($p > 0.05$).

Since there is still a gap in the performance of the ML models and the LOO baseline, we tried to understand how to further improve the explainability of the models via our baseline. To do so, we defined the \textit{Purity} of a problem as the fraction of instances within the same problem that share the majority label (e.g., a purity of 1 means all instances in the problem share the same label, while 0.5 means an even split). The overall dataset has an average family purity of 0.79. We found that the LOO baseline dominated the homogeneous, pure families (average purity of 0.76 when the baseline outperformed the ML model). Conversely, 83.6\% of all instances where the ML model successfully outperformed the baseline came from heterogeneous, mixed problem families with a purity between 0.6 and 0.7. This means that, in those cases, the majority label was not a reliable predictor of the optimal solver and a more refined procedure should be used.

When mapping these discordant predictions to execution times, we observed that the overall average best time was 567 seconds. Instances where ML models correctly predicted the optimal solver (LOO got it wrong) had an average best time of 482 seconds. Conversely, instances where the LOO baseline was correct (ML got it wrong) had an average best time of 625 seconds, meaning that, in general, the majority of instances on which the ML models outperformed the LOO baseline are comprised of instances which have a moderate difficulty: 80.6\% of the ML models' competitive edge came from instances that took less than 15 minutes to solve, with 44.7\% coming from easy instances (under 20 seconds). 

To isolate the ML models' advantage, we introduced a \textit{Hybrid Oracle Baseline} that functions identically to the LOO baseline, but blindly guesses "Parallel" if a problem family has a low purity score (Purity $< 0.6$). This heuristic closed almost half the remaining accuracy gap (68.53\% accuracy). Furthermore, against this hybrid baseline, Choco, Gecode, and Gurobi lost almost all statistical edge (only 9 out of 45 single models remained significant). 
The sole exception was OR-Tools since 12 out of 15 OR-Tools single models remained statistically significant against the Hybrid Oracle. By investigating which instances were classified correctly by the ML models but misclassified by the baseline, we found out that the vast majority ($\sim 71\%$) of the cases where the ML models outperformed the baseline were in instances with solving time below 5 minutes, where the baseline's blind guessing of parallel would lead to a misclassification since those instances likely suffered from parallelisation overhead. 

\begin{table}[!tbp]
    \centering
    \caption{Comparison of standard split ML models against the Leave-One-Out (LOO) baseline and the Hybrid Oracle baseline. We report the fraction of models that are statistically significantly better than the respective baseline (Nadeau \& Bengio-corrected resampled t-test, $p < 0.05$), along with the mean Cohen's Kappa ($\kappa$) and mean Jaccard Index across all models of that type. For a fine-grained breakdown of these results by feature representation and ML algorithm, see~\cref{sec:detailed_baseline_comparison}.}
    \label{tab:baseline_comparison}
    \resizebox{\textwidth}{!}{%
    \begin{tabular}{||l||c|c|c||c|c|c||}
    \hline
    \multirow{2}{*}{\textbf{Model Strategy}} & \multicolumn{3}{c||}{\textbf{vs. LOO}} & \multicolumn{3}{c||}{\textbf{vs. Hybrid Oracle}} \\
    \cline{2-4} \cline{5-7}
    & Signif. Models & $\kappa$ & Jaccard & Signif. Models & $\kappa$ & Jaccard \\
    \hline
    Single     & 35 / 60 (58.3\%) & 0.493 & 0.597 & 21 / 60 (35.0\%) & 0.516 & 0.676 \\
    same-cores & 4 / 15 (26.7\%)   & 0.408 & 0.587 & 7 / 15 (46.7\%)   & 0.354 & 0.620 \\
    same-solver   & 4 / 20 (20.0\%)  & 0.544 & 0.656 & 4 / 20 (20.0\%)  & 0.522 & 0.684 \\
    \hline
    \end{tabular}%
    }
\end{table}

As shown in Table \ref{tab:baseline_comparison}, the high degree of overlap between the ML models and these naive baselines is quantified by Cohen's Kappa ($\kappa$) and the Jaccard Index. Cohen's Kappa measures the inter-rater reliability between the ML model's predictions and the baseline's predictions, factoring out the agreement that would occur simply by chance. The observed $\kappa$ values (averaging around $0.50$ for single and same-solver models) indicate "moderate" to "substantial" agreement beyond chance. Similarly, the Jaccard Index (which measures the direct intersection over union for the positive predictions) remains consistently high, ranging from $0.59$ to $0.68$. 
These numbers indicate that despite testing feature sets of different natures and utilising sophisticated architectures, the ML models are effectively learning the same heuristic modelled by our simple baselines: identifying structural problem families and applying their majority class. A Jaccard index of 0.68 means that when either the ML model or the Hybrid Oracle predicts a solver will benefit from parallelisation, they predict it for the exact same instances 68\% of the time. This overlap explains why the overall accuracy and the statistical significance fail to improve across different feature sets and ML strategies, and why up to 80\% of the models (in the same-solver split) fail to demonstrate any statistical significance over blindly applying the Hybrid Oracle rule.

\paragraph{Why problem split models fail}
Having understood the heavy reliance of the models in the standard split on structural problem-family data, it makes it easier to explain why the models fail in the problem split setting. In general, we see models reaching an average of $\sim$58\% accuracy, barely better than chance and the majority classifier.
When subdividing the model predictions based on the solving time, we observe that for non-timeouts the models tend to predict the parallel solver (60\% of the time), but on timeout instances this trend inverts, and the models predict the sequential solver more often ($>60\%$) across all three evaluation modes (Single, same-cores, same-solver). Thus, it is likely that models are relying on some kind of information on the instance hardness as a proxy for the parallelisation benefits. 

The issue with blindly predicting sequential on timeout instances is that for instances where the parallel solver manages to find a better solution, these benefits are not recognised by the model and, in fact, on that kind of instances, the models achieve only a $\sim$43\% accuracy. 

When subdivided by solver, Choco, Gecode, and Gurobi all suffered from this timeout inversion (e.g., Choco jumped from predicting Sequential 24\% of the time on $<20$s instances to 52\% of the time on timeouts). Once again, OR-Tools was the sole exception, maintaining a flat prediction distribution (predicting Sequential $\sim$30\% of the time regardless of instance hardness).

In summary, to answer RQ2, our results show two clear trends: when information of the problem family is available (standard split), the models almost solely rely on that information alone to predict parallel performance. On the other hand, when this information is not available (problem split), the models loosely rely on instance hardness to predict parallel performance, but fail to capture the trade-off between parallelisation overhead and speedup for easy instances and cannot be reliably used to predict parallel performance. These patterns are shared for all models across feature sets, model types and training procedures, indicating that these trends are not tied to specific algorithmic properties but reflect the inherent structure of the parallel speedup landscape. Thus, it is possible to predict whether a parallel speedup is expected for a given instance if it is possible to map it to a problem family where the expected speedup is known. 

We would like to conclude by remarking that although the Hybrid Oracle currently uses test labels to estimate problem-family purity, with more instances than the five or ten currently available per family, purity could be estimated reliably from training data alone, turning the oracle into a practical prediction strategy.

\section{Conclusions}\label{sec:conclusions}
In this paper, we have shown that parallelising constraint solvers does not automatically translate into better performance: additional cores often yield only modest gains and, in several cases, even lead to regressions. We have also shown that predicting the benefit of parallelism is heavily tied to problem families and cannot generalise to unseen problem classes. 

Our findings highlight two fundamental barriers to effective solver selection in the context of parallel constraint solving. First, performance differences are highly instance-dependent: no single configuration dominates uniformly, and improvements often arise only on a specific (possibly small) subset of instances. Consequently, parallel solvers should employ diverse search strategies rather than parallelising the same search. Indeed, the portfolio-based solvers in our evaluation benefit the most from parallel execution. Furthermore, while machine learning models do not generalise to unseen problem classes, even when they are tasked to predict on instances from known problems, they mostly collapse to a rather simple prediction strategy. This indicates that the use of machine learning in the decision process may not be beneficial and simple heuristics may result in the same outcome.

In future work, we plan to study the impact of runtime overhead and resource contention when multiple (possibly parallel) solvers are executed concurrently, an aspect often neglected in portfolio research, where parallelisation is typically assumed to be overhead-free and extrapolated from sequential performance~\cite{DBLP:conf/aaai/KashgaraniK21}. We also plan to explore dynamic portfolio solvers that decide not only which solver (or static sub-portfolio) to run, but also how many cores to allocate to each component.

\bibliographystyle{splncs04}
\bibliography{bibliography}

\newpage
\appendix
\section{Overall Performance of Solvers}\label{sec:cactus_plots}
\begin{figure}
    \centering
    \includegraphics[width=.49\textwidth]{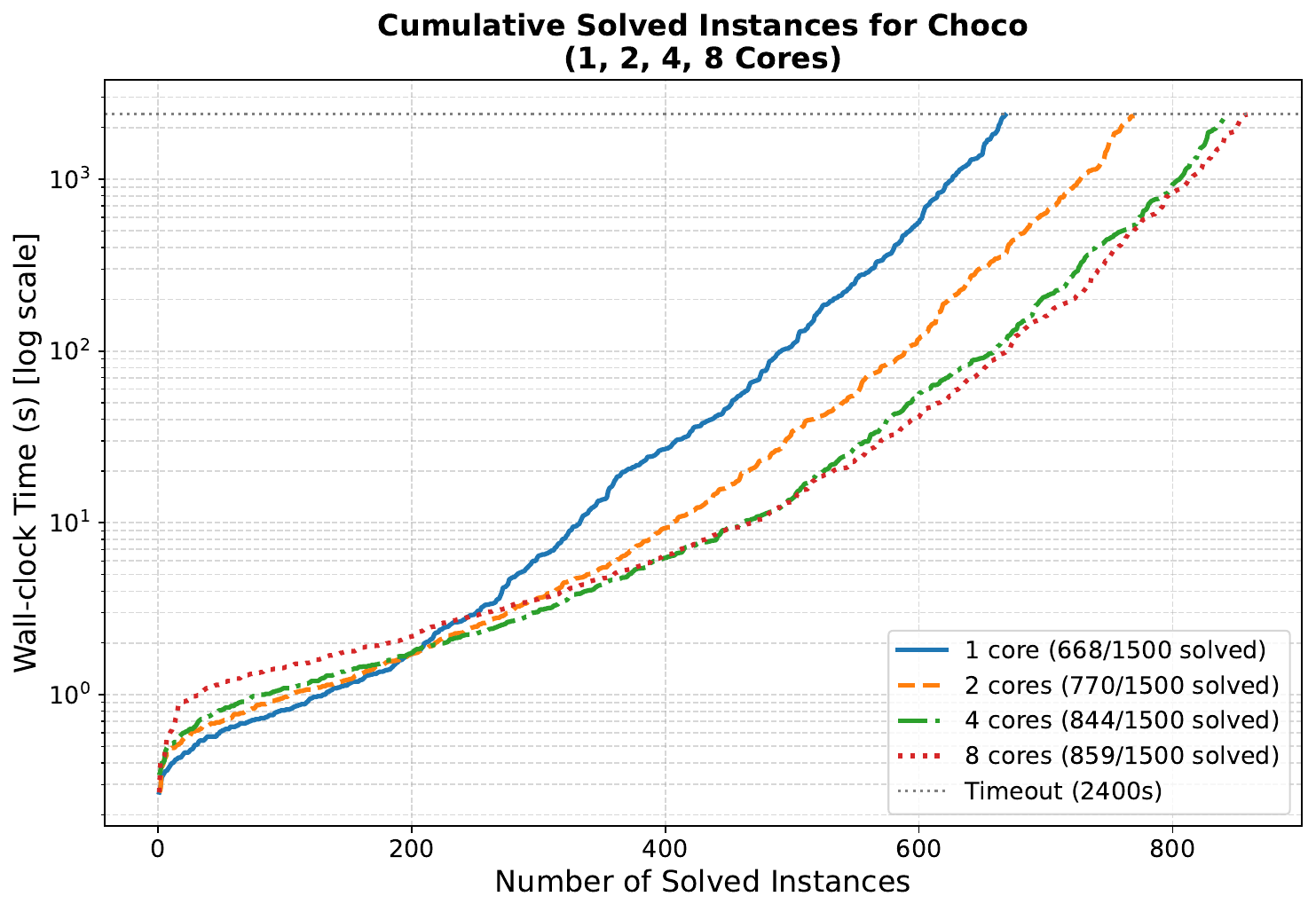}
    \includegraphics[width=.49\textwidth]{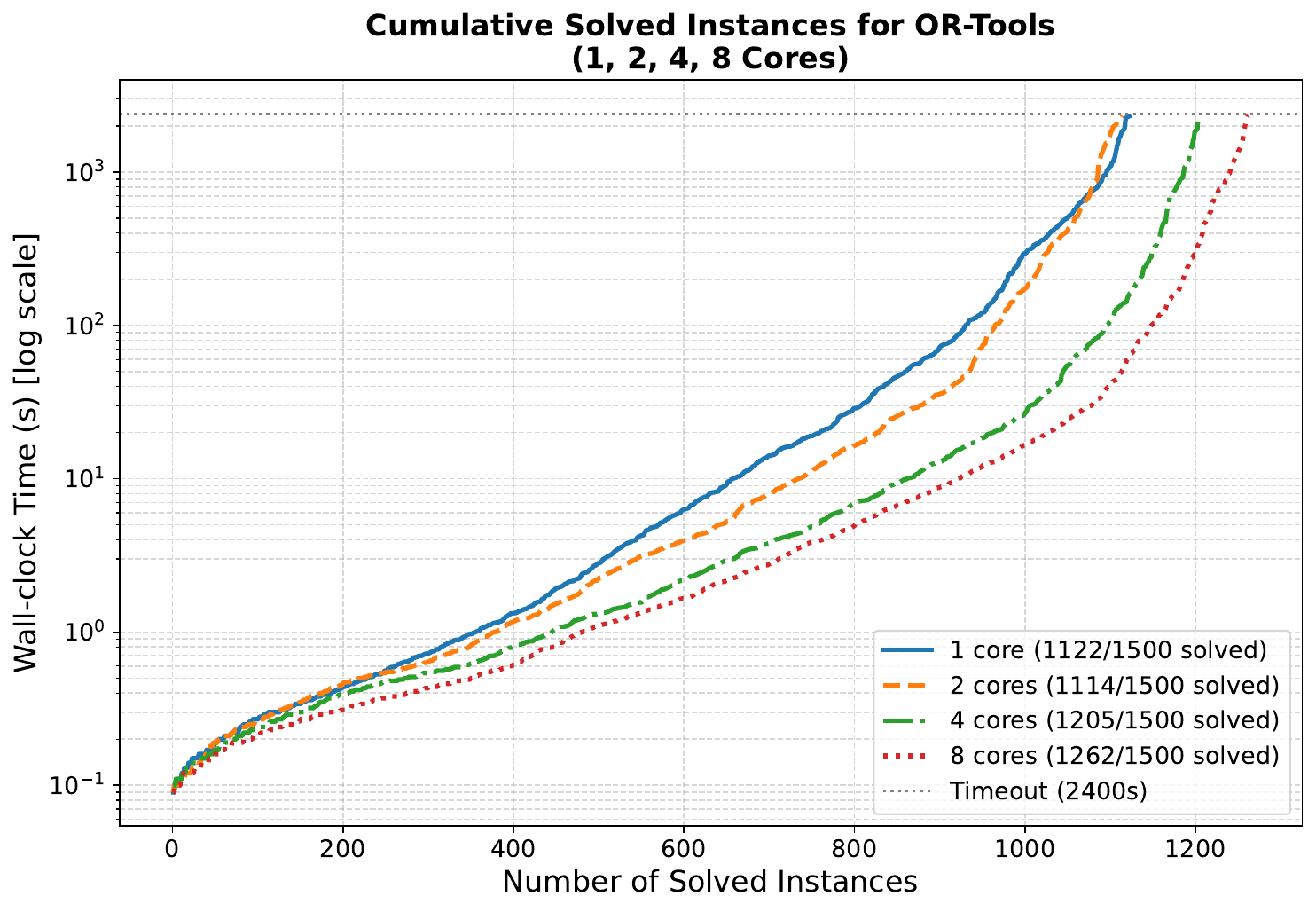}
    \includegraphics[width=.49\textwidth]{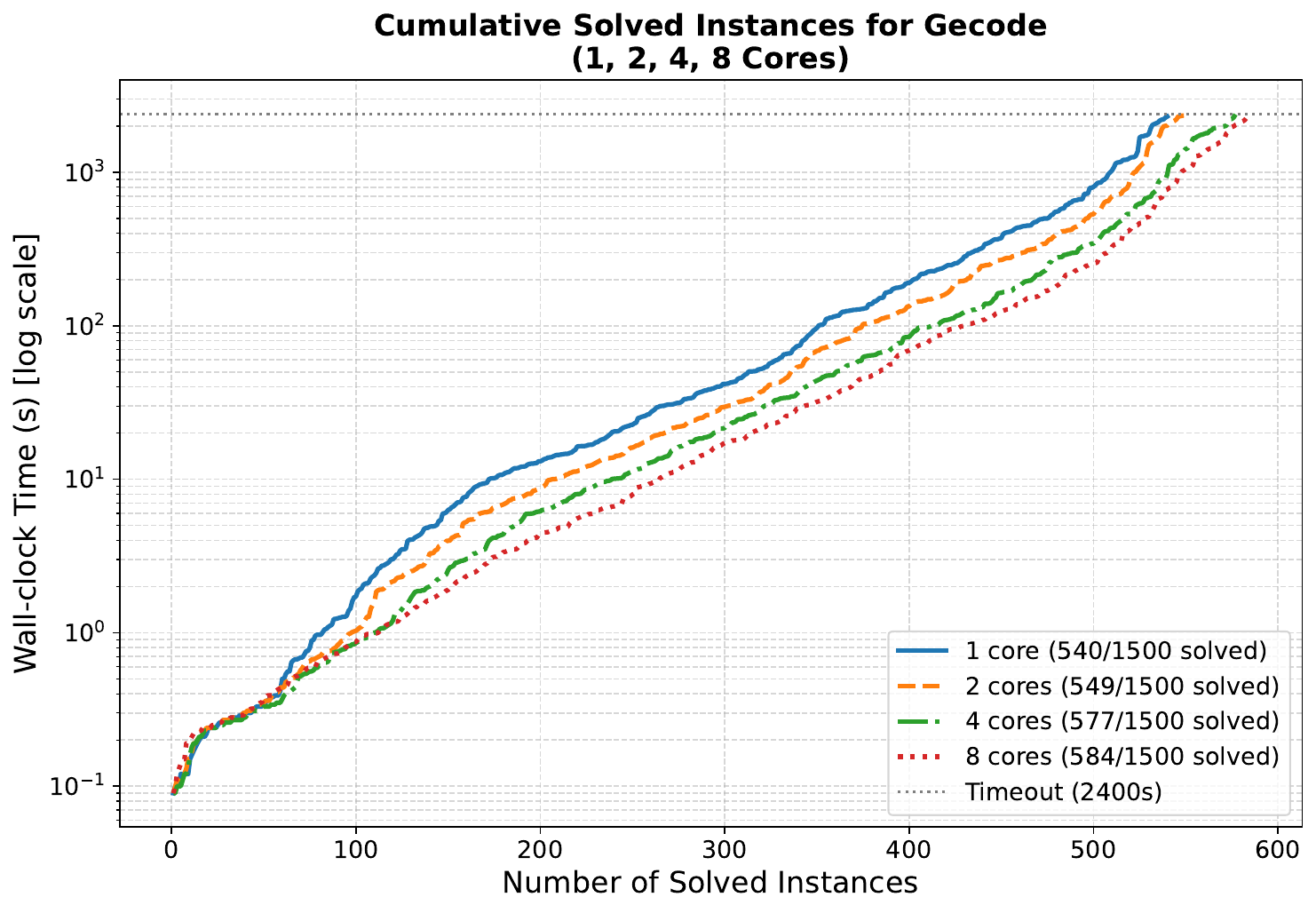}
    \includegraphics[width=.49\textwidth]{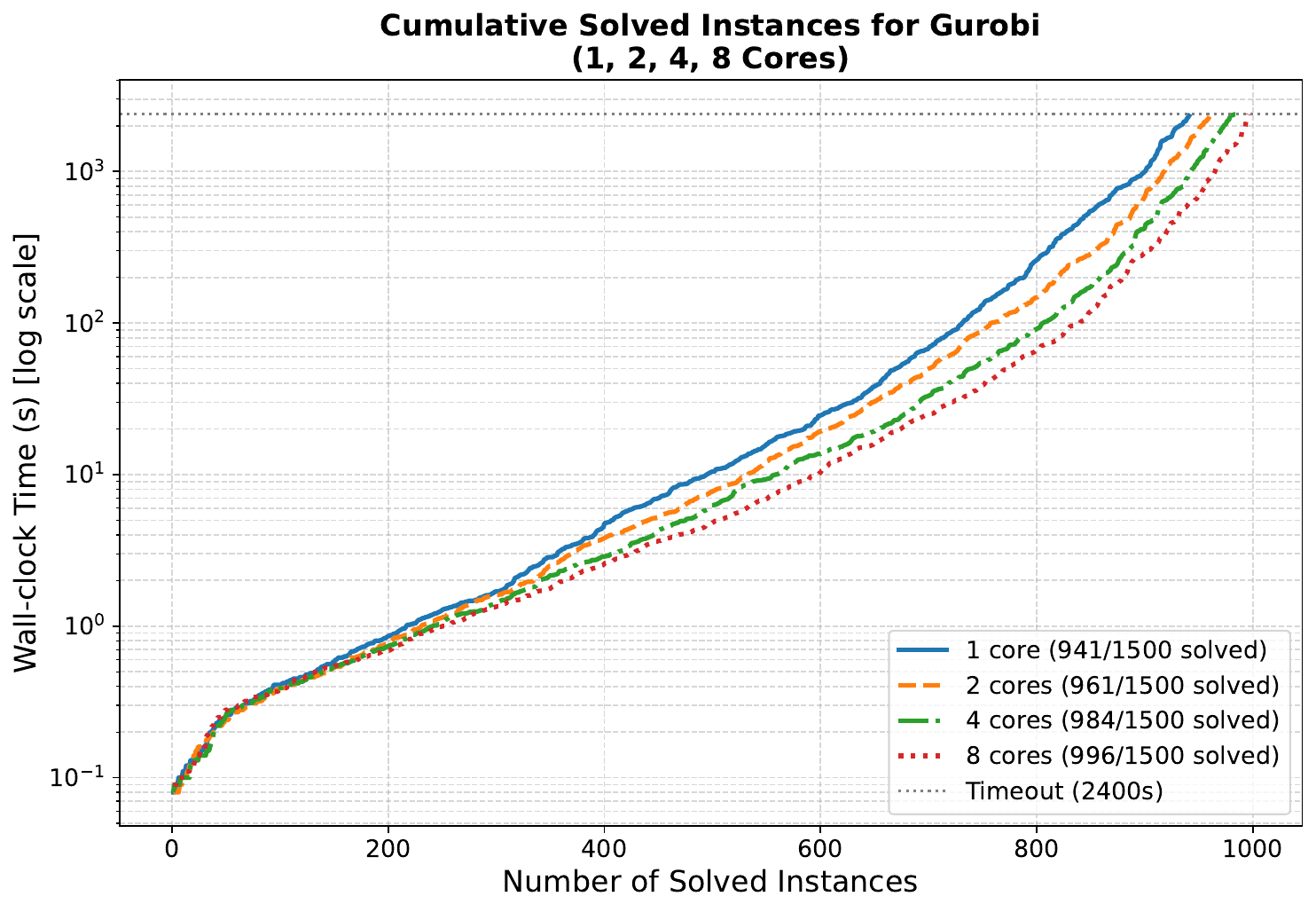}
    \caption{Solved instances over time for each solver and configuration. An instance is considered solved if the solver has found an optimal solution within the 2400 seconds time limit. The plot shows on the x-axis the number of solved instances and the y-axis the wall-clock time (in seconds) on a logarithmic scale.}
    \label{fig:cactus}
\end{figure}

Figure \ref{fig:cactus} shows the results of all solvers as a function of solved instances over time. We considered an instance to be solved if it found the optimal solution within the 2400 seconds time limit. The plot shows on the x-axis the number of solved instances and the y-axis the wall-clock time (in seconds) on a logarithmic scale.

\section{Repeated runs}\label{sec:appendix_reproducibility}
To rigorously assess the experimental reproducibility and the effects of parallel non-determinism, we executed three independent runs (Run~0, Run~1, and Run~2) on all 200 instances across the 2025 and 2026 MiniZinc Challenge benchmarks. Each run encompasses four solvers (Choco, OR-Tools, Gecode, and Gurobi) evaluated sequentially (1 core) and under parallel configurations (2, 4, and 8 cores).

Table~\ref{tab:pairwise_reproducibility} provides pairwise comparisons between the three runs, evaluating overall execution status, proven optimality, objective value agreement, and runtime correlation. On instances proven optimal across pairs, the median absolute runtime shift remains under one second, with a rank-order correlation of Spearman $\rho \ge 0.981$. Across all 3,200 instances (penalized via PAR2), runtime correlation reaches $\rho \ge 0.987$.

\begin{table}[htbp]
\centering
\small
\caption{Pairwise consistency metrics across the three independent experimental runs ($N=3{,}200$ instances per comparison).}
\label{tab:pairwise_reproducibility}
\begin{tabular}{@{}lccc@{}}
\toprule
\textbf{Metric} & \textbf{Run 0 vs Run 1} & \textbf{Run 0 vs Run 2} & \textbf{Run 1 vs Run 2} \\
\midrule
Execution Status Agreement & 98.94\% & 99.00\% & 99.12\% \\
Optimality Agreement & 98.94\% & 98.91\% & 98.72\% \\
Cohen's Kappa ($\kappa$) on Optimality & 0.979 & 0.978 & 0.974 \\
Objective Value Variation & 14.06\% & 13.56\% & 13.59\% \\
\midrule
\multicolumn{4}{@{}l}{\textit{Mutually Optimal Instances}} \\
Mutually Optimal Count ($N$) & 1,529 & 1,534 & 1,524 \\
Runtime Pearson Correlation ($r$) & 0.923 & 0.949 & 0.911 \\
Runtime Spearman Correlation ($\rho$) & 0.981 & 0.984 & 0.983 \\
Median Absolute Runtime Shift & 1.03\,s & 0.66\,s & 1.11\,s \\
\midrule
\multicolumn{4}{@{}l}{\textit{All Instances (PAR2)}} \\
PAR2 Pearson Correlation ($r$) & 0.993 & 0.989 & 0.988 \\
PAR2 Spearman Correlation ($\rho$) & 0.992 & 0.988 & 0.987 \\
\bottomrule
\end{tabular}
\end{table}

Table~\ref{tab:reproducibility_breakdown} breaks down three-way reproducibility (requiring unanimous agreement across all three runs) by solver and by core count. Unanimous optimality agreement is over 97\% across all solvers and reaches 99.0\% for Gecode. Notably, the optimality flip rate (instances where at least one run differed in optimality from the others) increases monotonically with thread concurrency, rising from $0.62\%$ on 1 core to $2.62\%$ on 8 cores. Status discrepancies were predominantly driven by memory limit boundaries in multithreaded MIP/CP tree exploration (accounting for 32 discrepancies in Gurobi and 8 in OR-Tools).

\begin{table}[htbp]
\centering
\small
\caption{Three-way reproducibility breakdown across all three runs by solver and core count ($N=800$ instances per row).}
\label{tab:reproducibility_breakdown}
\begin{tabular}{@{}l|c|c|c@{}}
\toprule
\textbf{Group} & \textbf{Status Agreement} & \textbf{Optimality Agreement} & \textbf{Optimality Flip Rate} \\
\midrule
Choco   & 99.25\% & 98.00\% & 2.00\% \\
OR-Tools  & 99.00\% & 98.38\% & 1.62\% \\
Gecode  & 99.88\% & 99.00\% & 1.00\% \\
Gurobi  & 96.00\% & 97.75\% & 2.25\% \\
\midrule
1 Core  & 98.88\% & 99.38\% & 0.62\% \\
2 Cores & 99.25\% & 98.12\% & 1.88\% \\
4 Cores & 99.12\% & 98.25\% & 1.75\% \\
8 Cores & 96.88\% & 97.38\% & 2.62\% \\
\midrule
\textbf{Overall} & \textbf{98.53\%} & \textbf{98.28\%} & \textbf{1.72\%} \\
\bottomrule
\end{tabular}
\end{table}

Finally, Table~\ref{tab:solved_instances_3runs} summarizes the total number of solved (proven optimal) instances per configuration in each run. The maximum difference between any two runs on any 100-instance problem suite never exceeds 3 instances.

\begin{table}[htbp]
\centering
\small
\caption{Number of solved instances per solver and core configuration across the three independent runs (100 instances per challenge year).}
\label{tab:solved_instances_3runs}
\begin{tabular}{@{}lcccccccc@{}}
\toprule
 & \multicolumn{4}{c}{\textbf{MiniZinc Challenge 2025}} & \multicolumn{4}{c}{\textbf{MiniZinc Challenge 2026}} \\
\cmidrule(lr){2-5} \cmidrule(lr){6-9}
\textbf{Solver / Cores} & \textbf{Run 0} & \textbf{Run 1} & \textbf{Run 2} & \textbf{Max $\Delta$} & \textbf{Run 0} & \textbf{Run 1} & \textbf{Run 2} & \textbf{Max $\Delta$} \\
\midrule
Choco 1  & 36 & 36 & 36 & 0 & 39 & 39 & 39 & 0 \\
Choco 2  & 41 & 42 & 41 & 1 & 43 & 44 & 42 & 2 \\
Choco 4  & 44 & 43 & 45 & 2 & 48 & 46 & 48 & 2 \\
Choco 8  & 43 & 43 & 45 & 2 & 49 & 46 & 47 & 3 \\
\midrule
OR-Tools 1 & 63 & 62 & 63 & 1 & 65 & 65 & 66 & 1 \\
OR-Tools 2 & 61 & 61 & 63 & 2 & 65 & 65 & 65 & 0 \\
OR-Tools 4 & 70 & 70 & 71 & 1 & 75 & 73 & 75 & 2 \\
OR-Tools 8 & 73 & 73 & 73 & 0 & 82 & 81 & 80 & 2 \\
\midrule
Gecode 1 & 28 & 28 & 28 & 0 & 25 & 25 & 25 & 0 \\
Gecode 2 & 28 & 29 & 29 & 1 & 27 & 25 & 26 & 2 \\
Gecode 4 & 30 & 30 & 33 & 3 & 27 & 27 & 27 & 0 \\
Gecode 8 & 31 & 33 & 32 & 2 & 27 & 27 & 27 & 0 \\
\midrule
Gurobi 1 & 41 & 41 & 40 & 1 & 65 & 64 & 63 & 2 \\
Gurobi 2 & 43 & 42 & 42 & 1 & 63 & 62 & 62 & 1 \\
Gurobi 4 & 44 & 44 & 43 & 1 & 66 & 65 & 65 & 1 \\
Gurobi 8 & 46 & 44 & 45 & 2 & 65 & 64 & 64 & 1 \\
\bottomrule
\end{tabular}
\end{table}

\section{SMAC hyperparameters}\label{sec:hyperparameters}
For SMAC, we allowed the tuning process to run for one hour and the available models to choose from were (i) Support Vector Machines, (ii) Random Forest, (iii) Hist Gradient Boosting, and (iv) Multi-layer Perceptrons, each with its own set of hyperparameters to choose from, as well as feature preprocessing via PCA. All available hyperparameters are detailed in Table~\ref{tab:smac_hyperparameters}. In Tables \ref{tab:smac_model_distribution} and \ref{tab:smac_regression_distribution} we report the distribution of the models selected by SMAC across the different classification and regression tasks respectively.

\begin{table}[htbp]
\centering
\caption{Hyperparameter search space and configuration options optimized via SMAC across models and feature preprocessing components.}
\label{tab:smac_hyperparameters}
\resizebox{\textwidth}{!}{%
\begin{tabular}{@{}llllc@{}}
\toprule
\textbf{Component} & \textbf{Hyperparameter} & \textbf{Type} & \textbf{Domain / Range (Scale)} & \textbf{Default} \\
\midrule
\multirow{3}{*}{\shortstack[l]{PCA\\Preprocessing}} 
  & \texttt{use\_pca} & Categorical & $\{\text{True}, \text{False}\}$ & False \\
  & \texttt{pca\_variance} & Float & $[0.50, 0.99]$ (linear)$^\text{a}$ & 0.90 \\
  & \texttt{pca\_whiten} & Categorical & $\{\text{True}, \text{False}\}^\text{a}$ & False \\
\midrule
Model Selection 
  & \texttt{classifier} / \texttt{regressor} & Categorical & $\{\text{svm}, \text{rf}, \text{hist\_gb}, \text{mlp}\}$ & \texttt{rf} \\
\midrule
\multirow{9}{*}{\shortstack[l]{Support Vector\\Machines\\(SVM / SVR)}} 
  & \texttt{svm\_C} & Float & $[10^{-4}, 10^{4}]$ (log) & $1.0$ \\
  & \texttt{svm\_kernel} & Categorical & $\{\text{linear}, \text{rbf}, \text{poly}, \text{sigmoid}\}$ & \texttt{rbf} \\
  & \texttt{svm\_gamma\_type} & Categorical & $\{\text{scale}, \text{auto}, \text{custom}\}$ & \texttt{scale} \\
  & \texttt{svm\_gamma\_value} & Float & $[10^{-5}, 10.0]$ (log)$^\text{b}$ & $10^{-2}$ \\
  & \texttt{svm\_degree} & Integer & $[2, 5]$$^\text{c}$ & 3 \\
  & \texttt{svm\_coef0} & Float & $[-1.0, 10.0]$ (linear)$^\text{d}$ & 0.0 \\
  & \texttt{svm\_tol} & Float & $[10^{-5}, 10^{-1}]$ (log) & $10^{-3}$ \\
  & \texttt{svm\_shrinking} & Categorical & $\{\text{True}, \text{False}\}$ & True \\
  & \texttt{svm\_epsilon} & Float & $[10^{-4}, 1.0]$ (log)$^\text{e}$ & $0.1$ \\
\midrule
\multirow{8}{*}{\shortstack[l]{Random Forest\\(RF)}} 
  & \texttt{rf\_n\_estimators} & Integer & $[10, 3000]$ (log) & 100 \\
  & \texttt{rf\_max\_depth} & Integer & $[2, 150]$ (log) & 15 \\
  & \texttt{rf\_min\_samples\_split} & Integer & $[2, 100]$ & 2 \\
  & \texttt{rf\_min\_samples\_leaf} & Integer & $[1, 50]$ & 1 \\
  & \texttt{rf\_max\_features} & Categorical & $\{\text{sqrt}, \text{log2}, \text{all}\}$ & \texttt{sqrt} \\
  & \texttt{rf\_bootstrap} & Categorical & $\{\text{True}, \text{False}\}$ & True \\
  & \texttt{rf\_criterion} (clf) & Categorical & $\{\text{gini}, \text{entropy}, \text{log\_loss}\}$ & \texttt{gini} \\
  & \texttt{rf\_criterion} (reg) & Categorical & $\{\text{sq.\_error}, \text{abs.\_error}, \text{friedman\_mse}\}$ & \texttt{sq.\_error} \\
\midrule
\multirow{6}{*}{\shortstack[l]{HistGradient\\Boosting\\(HGB)}} 
  & \texttt{hgb\_max\_iter} & Integer & $[10, 1000]$ (log) & 100 \\
  & \texttt{hgb\_learning\_rate} & Float & $[10^{-3}, 1.0]$ (log) & 0.1 \\
  & \texttt{hgb\_max\_leaf\_nodes} & Integer & $[10, 256]$ (log) & 31 \\
  & \texttt{hgb\_min\_samples\_leaf} & Integer & $[1, 50]$ & 20 \\
  & \texttt{hgb\_l2\_regularization} & Float & $[10^{-6}, 10.0]$ (log) & $10^{-6}$ \\
  & \texttt{hgb\_loss} & Categorical & $\{\text{squared\_error}, \text{absolute\_error}\}^\text{e}$ & \texttt{sq.\_error} \\
\midrule
\multirow{6}{*}{\shortstack[l]{Multi-Layer\\Perceptron\\(MLP)}} 
  & \texttt{mlp\_hidden\_layers} & Categorical & 9 architecture presets$^\text{f}$ & \texttt{medium} \\
  & \texttt{mlp\_alpha} & Float & $[10^{-6}, 10.0]$ (log) & $10^{-4}$ \\
  & \texttt{mlp\_learning\_rate\_init} & Float & $[10^{-5}, 10^{-1}]$ (log) & $10^{-3}$ \\
  & \texttt{mlp\_activation} & Categorical & $\{\text{relu}, \text{tanh}, \text{logistic}\}$ & \texttt{relu} \\
  & \texttt{mlp\_solver} & Categorical & $\{\text{adam}, \text{sgd}\}$ & \texttt{adam} \\
  & \texttt{mlp\_early\_stopping} & Categorical & $\{\text{True}, \text{False}\}$ & False \\
\bottomrule
\end{tabular}%
}
\vspace{1.5mm}
\begin{minipage}{\linewidth}
\tiny
$^\text{a}$Conditioned on \texttt{use\_pca} = True. \quad
$^\text{b}$Conditioned on \texttt{svm\_gamma\_type} = \texttt{custom}. \quad
$^\text{c}$Conditioned on \texttt{svm\_kernel} = \texttt{poly}. \\
$^\text{d}$Conditioned on \texttt{svm\_kernel} $\in$ \{\texttt{poly}, \texttt{sigmoid}\}. \quad
$^\text{e}$Active for regression models only. \\
$^\text{f}$Architecture presets: \texttt{tiny}: $(16,)$, \texttt{small}: $(32,)$, \texttt{medium}: $(100,)$, \texttt{large}: $(100, 50)$, \texttt{xlarge}: $(256, 128)$, \texttt{wide}: $(256,)$, \texttt{two\_layer\_small}: $(64, 32)$, \texttt{deep}: $(50, 50, 50)$, and \texttt{deeper}: $(100, 100, 100)$.
\end{minipage}
\end{table}

\begin{table}[htbp]
\centering
\caption{Distribution of SMAC-selected classification model architectures and PCA activation across all regimes (Single, same-cores, same-solver). The selections are grouped by feature representation and data split method (Standard vs. Problem Split).}
\label{tab:smac_model_distribution}
\resizebox{0.85\textwidth}{!}{%
\begin{tabular}{l|c|cccc|c}
\toprule
\textbf{Features} & \textbf{Problem Split} & \textbf{HistGB} & \textbf{RF} & \textbf{SVM} & \textbf{MLP} & \textbf{PCA Active} \\
\midrule
\multirow{2}{*}{fzn2feat} & False & 64 & 24 & 6 & 1 & 2 / 95 (2.1\%) \\
 & True & 37 & 39 & 5 & 14 & 12 / 95 (12.6\%) \\
\midrule
\multirow{2}{*}{zinc2wl} & False & 77 & 9 & 4 & 5 & 12 / 95 (12.6\%) \\
 & True & 49 & 33 & 1 & 12 & 10 / 95 (10.5\%) \\
\midrule
\multirow{2}{*}{encoder} & False & 55 & 8 & 18 & 14 & 34 / 95 (35.8\%) \\
 & True & 23 & 36 & 12 & 24 & 39 / 95 (41.1\%) \\
\midrule
\textbf{Total (Std)} & False & \textbf{196 (68.8\%)} & \textbf{41 (14.4\%)} & \textbf{28 (9.8\%)} & \textbf{20 (7.0\%)} & 48 / 285 (16.8\%) \\
\textbf{Total (Prob)} & True & \textbf{109 (38.2\%)} & \textbf{108 (37.9\%)} & \textbf{18 (6.3\%)} & \textbf{50 (17.5\%)} & 61 / 285 (21.4\%) \\
\bottomrule
\end{tabular}%
}
\end{table}

\begin{table}[htbp]
\centering
\caption{Distribution of SMAC-selected regression model architectures and PCA activation across all regimes (Single, same-cores, same-solver). The selections are grouped by feature representation and data split method (Standard vs. Problem Split).}
\label{tab:smac_regression_distribution}
\resizebox{0.85\textwidth}{!}{%
\begin{tabular}{l|c|cccc|c}
\toprule
\textbf{Features} & \textbf{Problem Split} & \textbf{HistGB} & \textbf{RF} & \textbf{SVR} & \textbf{MLP} & \textbf{PCA Active} \\
\midrule
\multirow{2}{*}{fzn2feat} & False & 93 & 0 & 2 & 0 & 6 / 95 (6.3\%) \\
 & True & 54 & 27 & 14 & 0 & 25 / 95 (26.3\%) \\
\midrule
\multirow{2}{*}{zinc2wl} & False & 93 & 1 & 1 & 0 & 27 / 95 (28.4\%) \\
 & True & 53 & 26 & 16 & 0 & 24 / 95 (25.3\%) \\
\midrule
\multirow{2}{*}{encoder} & False & 56 & 1 & 38 & 0 & 75 / 95 (78.9\%) \\
 & True & 34 & 33 & 19 & 9 & 52 / 95 (54.7\%) \\
\midrule
\textbf{Total (Std)} & False & \textbf{242 (84.9\%)} & \textbf{2 (0.7\%)} & \textbf{41 (14.4\%)} & \textbf{0 (0.0\%)} & 108 / 285 (37.9\%) \\
\textbf{Total (Prob)} & True & \textbf{141 (49.5\%)} & \textbf{86 (30.2\%)} & \textbf{49 (17.2\%)} & \textbf{9 (3.2\%)} & 101 / 285 (35.4\%) \\
\bottomrule
\end{tabular}%
}
\end{table}

\section{MiniZinc Compilation and Model Errors}
During benchmark execution, a total of 12 problem instances failed during the MiniZinc flattening and compilation phase prior to solver invocation. Because these failures stem from bugs in the underlying MiniZinc models (\texttt{.mzn}) or undefined operations on specific data instances, they universally failed across all solvers and core configurations. Table \ref{tab:minizinc_compilation_errors} details the 12 instances, their problem families, and the technical root causes of their compilation failures.

\begin{table}[htbp]
\centering
\resizebox{\textwidth}{!}{%
\begin{tabular}{llllp{8cm}}
\toprule
\textbf{Problem} & \textbf{Year} & \textbf{Model} & \textbf{Instance} & \textbf{Error Description \& Technical Root Cause} \\
\midrule
\multirow{5}{*}{\texttt{cryptanalysis}} & \multirow{5}{*}{2016} & \multirow{5}{*}{\texttt{step1\_aes.mzn}} & \texttt{kb128\_n5\_obj11} & \multirow{5}{8cm}{\textbf{Index Set Mismatch}: Declared index sets of argument \texttt{DSR} in predicate \texttt{SR} are \texttt{[0..3, 0..3, 0..3]}, but assigned array has index sets \texttt{[0..4, 0..3, 0..3]} (or \texttt{[0..6, 0..3, 0..3]} for \texttt{kb192}), triggering an evaluation type mismatch during flattening.} \\
 &  &  & \texttt{kb128\_n5\_obj14} &  \\
 &  &  & \texttt{kb128\_n5\_obj16} &  \\
 &  &  & \texttt{kb128\_n5\_obj17} &  \\
 &  &  & \texttt{kb192\_n7\_obj10} &  \\
\midrule
\multirow{5}{*}{\texttt{yumi-dynamic}} & \multirow{5}{*}{2021} & \multirow{5}{*}{\texttt{yumi-dynamic.mzn}} & \texttt{p\_4\_GG\_GG\_grid\_3\_4} & \textbf{Undefined Evaluation}: Maximum of empty set in \texttt{suction\_order\_lengths} (line 531). \\
 &  &  & \texttt{p\_4\_GG\_GG\_grid\_7\_7} & \textbf{Undefined Evaluation}: Maximum of empty set in \texttt{suction\_order\_lengths} (line 531). \\
 &  &  & \texttt{p\_4\_SG\_SG\_grid\_3\_4} & \textbf{Undefined Evaluation}: Maximum of empty set in \texttt{max\_lwait} (line 805). \\
 &  &  & \texttt{p\_7\_SGSG\_GSG\_grid\_5\_5} & \textbf{Undefined Evaluation}: Maximum of empty set in \texttt{max\_lwait} (line 805). \\
 &  &  & \texttt{p\_10\_SSSSSS\_SSSS\_grid\_3\_3} & \textbf{Undefined Evaluation}: Maximum of empty set in \texttt{max\_lwait} (line 805). \\
\midrule
\multirow{2}{*}{\texttt{yumi-static}} & \multirow{2}{*}{2022} & \multirow{2}{*}{\texttt{yumi-static.mzn}} & \texttt{p\_4\_GG\_GG\_grid\_3\_3} & \textbf{Undefined Evaluation}: Maximum of empty set in \texttt{suction\_order\_lengths} (line 530). \\
 &  &  & \texttt{p\_10\_GGGGG\_GGGGG\_grid\_5\_5} & \textbf{Undefined Evaluation}: Maximum of empty set in \texttt{suction\_order\_lengths} (line 530). \\
\bottomrule
\end{tabular}%
}
\vspace{0.2cm}
\caption{The 12 MiniZinc Challenge problem instances that universally failed compilation and flattening across all solvers, grouped by problem family and technical error cause.}
\label{tab:minizinc_compilation_errors}
\end{table}

As summarized in Table \ref{tab:minizinc_compilation_errors}, the failures fall into two distinct categories:
\begin{enumerate}
    \item \textbf{Array Index Set Dimension Mismatch} (\texttt{cryptanalysis}): \\
    In \texttt{step1\_aes.mzn} (2016), the model defines a 3D state representation for AES round keys where the number of rounds in the instance generates an introduced array whose first dimension exceeds the declared parameter dimensions of the \texttt{SR} predicate. MiniZinc halts with an evaluation type mismatch during flattening.
    \item \textbf{Undefined Empty Set Aggregations} (\texttt{yumi-dynamic} and \texttt{yumi-static}): \\
    In these YuMi robot arm scheduling instances (from 2021 and 2022), specific problem configurations lack operations of certain types (e.g., suction orders or waiting phases), causing array comprehensions filtering these operations to evaluate to the empty set ($\emptyset$). Evaluating $\max(\emptyset)$ is mathematically undefined in standard MiniZinc semantics, aborting the compiler before FlatZinc generation.
\end{enumerate}
These 12 instances were completely omitted from model training and evaluation datasets across all experimental regimes.

\section{Marginal Contribution of Parallel Solvers in the MiniZinc Challenge 2026}\label{sec:marginal_contribution}
We computed the marginal contribution of the 16 parallel solvers (excluding sequential only ones) competing in the 2026 MiniZinc Challenge.

We evaluate marginal contributions under Greedy Forward Selection (Incremental Marginal Gain): Starting with an empty portfolio, we greedily add the solver that maximizes the marginal Borda score improvement to the Virtual Best Solver (VBS) evaluated against all participating solvers, until the complete VBS envelope (1446.35 points) is attained. Under this metric, OR-Tools is selected first (base VBS score: 1381.70), Gurobi 12 second (+33.34 points), Gecode third (+20.66 points), and CP Optimizer fourth (+6.30 points).
Table \ref{tab:solver_marginal_contributions} summarizes these metrics for the 16 participating solvers.

\begin{table}[htbp]
\centering
\begin{tabular}{lccc}
\toprule
\textbf{Solver} & \makecell{\textbf{Comp.}\\\textbf{Score}} & \makecell{\textbf{Incr. Gain}\\\textbf{(Borda)}} & \makecell{\textbf{Time}\\\textbf{Saved}} \\
\midrule
or-tools-par & 1515.60 & +1381.70 & 16743.5s \\
gurobi\_12-par & 1225.14 & +33.34 & 1464.9s \\
gecode-par & 540.71 & +20.66 & 57.5s \\
cp\_optimizer-par & 1199.84 & +6.30 & 11.0s \\
cplex-par & 966.55 & +1.94 & 44.9s \\
thornbill-par & 733.47 & +1.27 & 0.8s \\
qiuqi-mixsolver-par & 734.65 & +1.00 & 0.0s \\
highs-par & 735.94 & +0.10 & 0.1s \\
or-tools-ls-par & 716.50 & +0.03 & 0.2s \\
\midrule
choco-solver\_\_cp\_-par & 1040.54 & -- & 0.0s \\
choco-solver\_\_cp\_lcg\_-par & 916.55 & -- & 0.0s \\
scip-par & 707.27 & -- & 0.0s \\
yuck-par & 553.60 & -- & 0.0s \\
cbc-par & 300.56 & -- & 0.0s \\
crusher-par & 253.73 & -- & 0.0s \\
atlantis-par & 166.91 &-- & 0.0s \\
\bottomrule
\end{tabular}
\vspace{0.2cm}
\caption{Marginal contribution metrics for the 16 participating solvers in the 2026 MiniZinc Challenge parallel track (100 instances). Solvers are ordered by their Greedy Forward Selection step into the minimal VBS portfolio, followed by VBS inclusions and competition score.}
\label{tab:solver_marginal_contributions}
\end{table}

\section{Individual Model Results}
\label{sec:individual_model_results}

In this section, we provide the visualisations summarising results for each model configuration across the various data augmentation regimes analysed in the paper. The plots show performances aggregated by different feature sets (\texttt{fzn2feat}, \texttt{zinc2wl}, and \texttt{encoder}) and different data augmentation strategies (single, same-cores and same-solver) as well as by different data split strategies (standard or problem split).

\begin{figure}[htbp]
    \centering
    \includegraphics[width=\textwidth]{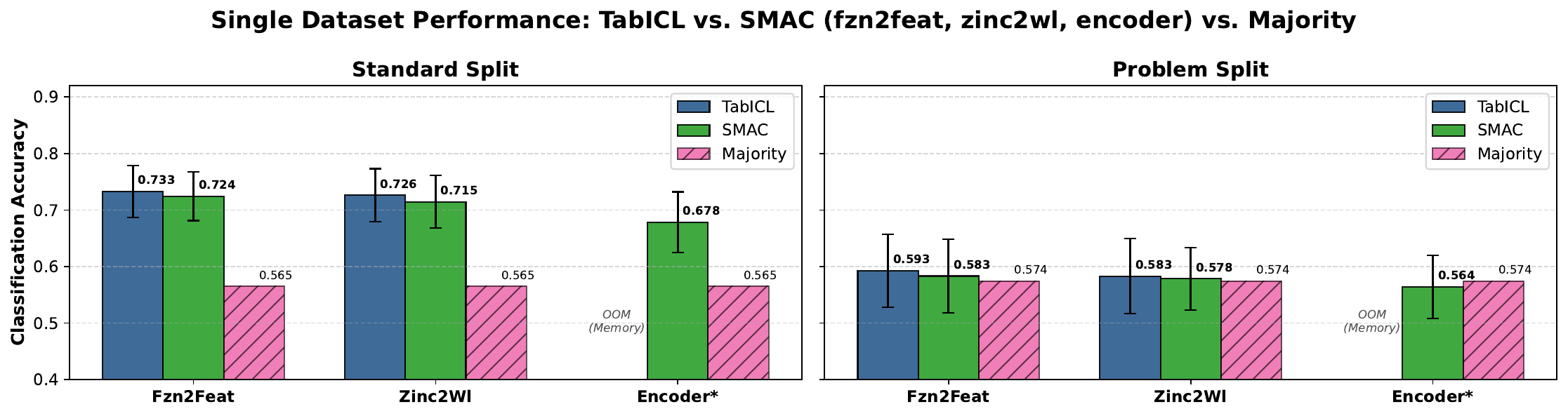}
    \caption{Aggregated prediction accuracy on single datasets comparing TabICL, SMAC, and the Majority baseline on standard split (left) and problem split (right) across feature sets. The asterisk on Encoder* indicates that TabICL was omitted for Encoder features due to memory constraints (Section~\ref{sec:rq2}). Error bars denote $\pm 1$ standard deviation across the 5 cross-validation folds.}
    \label{fig:single_aggregated}
\end{figure}

\begin{figure}[htbp]
    \centering
    \includegraphics[width=\textwidth]{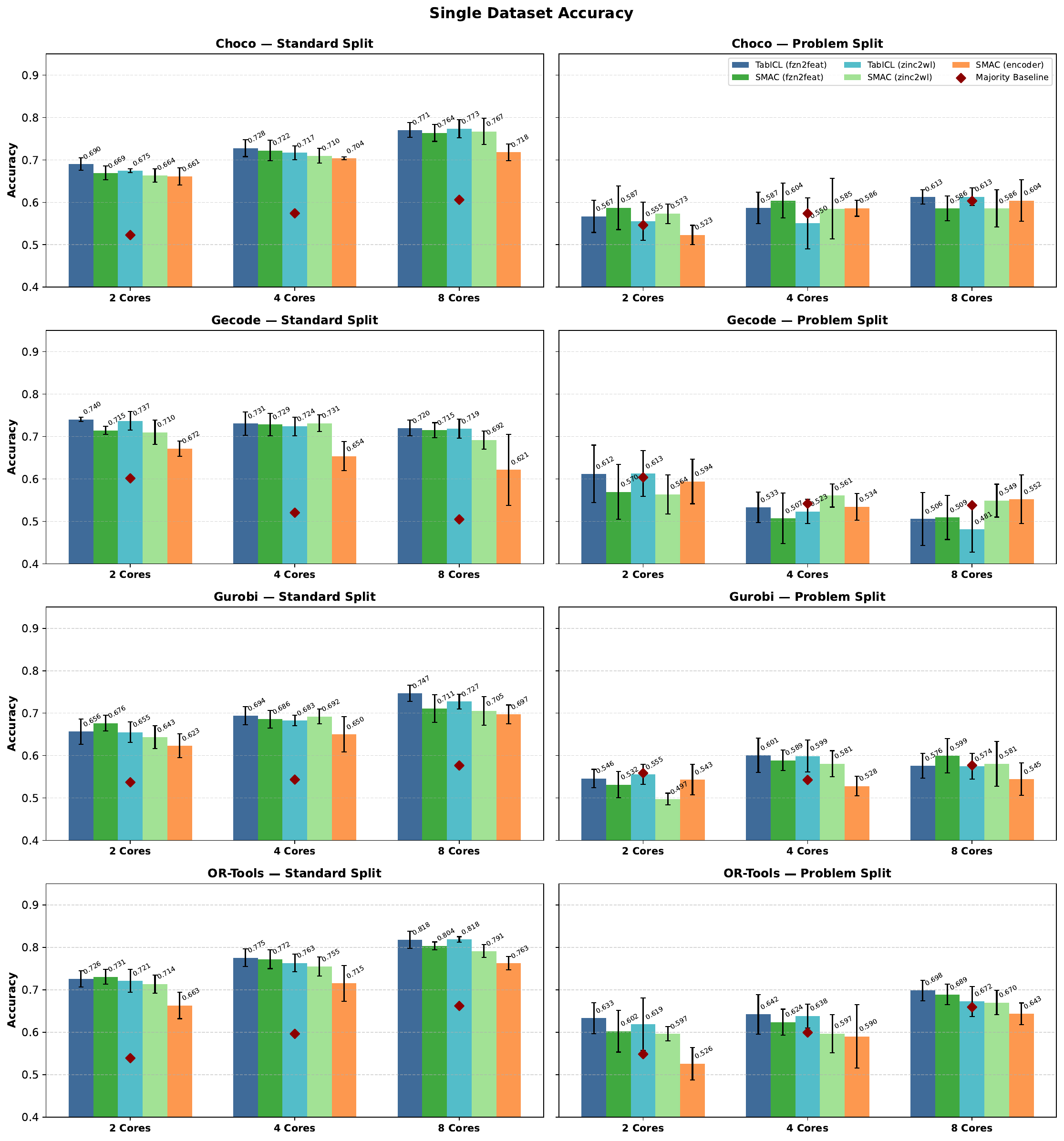}
    \caption{Prediction accuracy on single datasets across solvers (Choco, Gecode, Gurobi, OR-Tools) and core allocations (2, 4, 8 cores) comparing TabICL, SMAC, and the Majority baseline on standard and problem splits. Error bars denote $\pm 1$ standard deviation across the 5 cross-validation folds.}
    \label{fig:single_per_dataset}
\end{figure}

\begin{figure}[htbp]
    \centering
    \includegraphics[width=\textwidth]{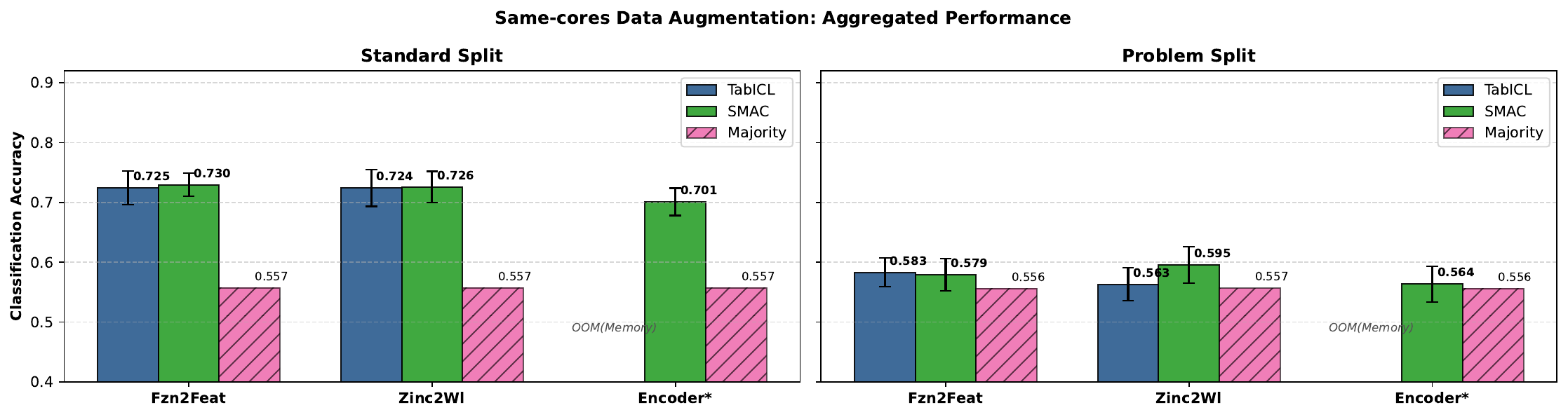}
    \caption{Aggregated prediction accuracy using same-cores data augmentation, summarising performance across the different feature sets and splits. The asterisk on Encoder* indicates that TabICL was omitted for Encoder features due to memory constraints (Section~\ref{sec:rq2}). Error bars denote $\pm 1$ standard deviation across the 5 cross-validation folds.}
    \label{fig:horizontal_aggregated}
\end{figure}

\begin{figure}[htbp]
    \centering
    \includegraphics[width=\textwidth]{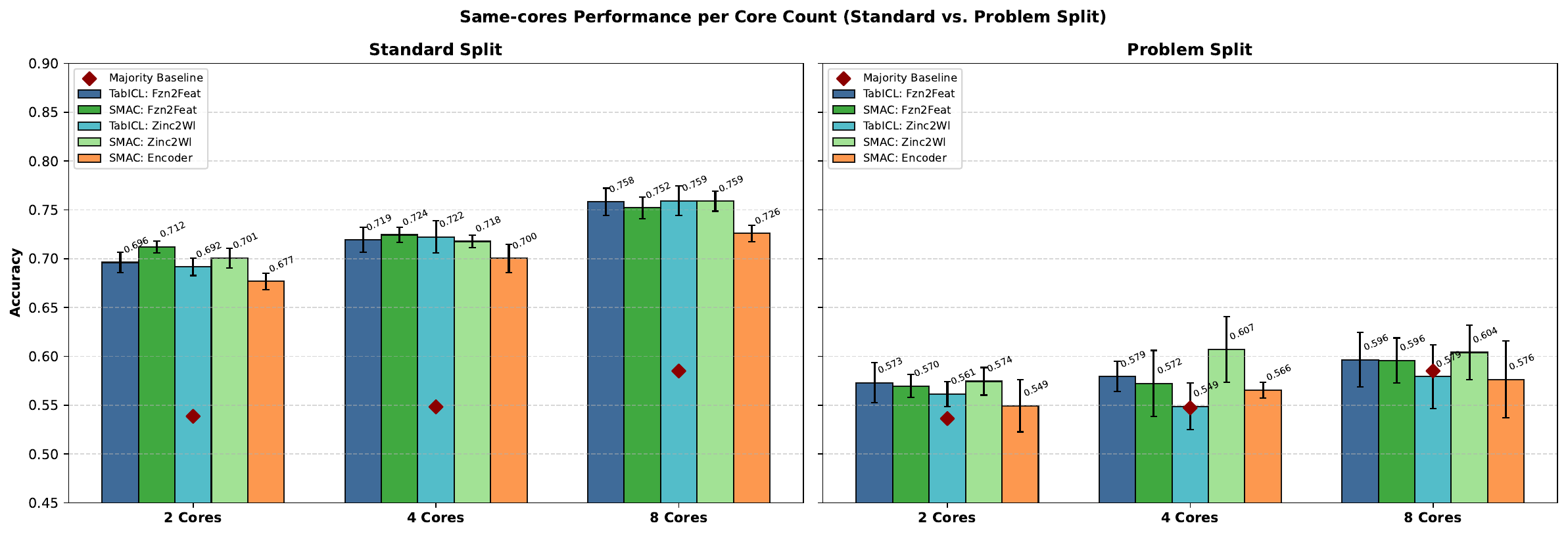}
    \caption{Detailed prediction accuracy for same-cores data augmentation broken down by the specific core allocation (2, 4, 8 cores) being analysed. Error bars denote $\pm 1$ standard deviation across the 5 cross-validation folds.}
    \label{fig:horizontal_per_core}
\end{figure}

\begin{figure}[htbp]
    \centering
    \includegraphics[width=\textwidth]{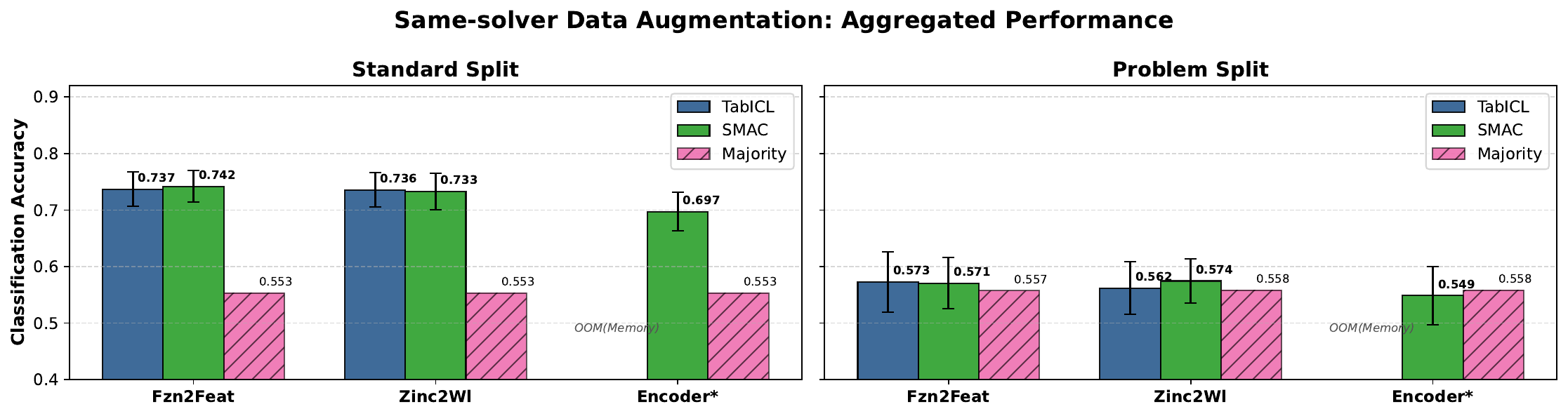}
    \caption{Aggregated prediction accuracy using same-solver data augmentation, highlighting the generalisation behaviour when models scale across hardware configurations. The asterisk on Encoder* indicates that TabICL was omitted for Encoder features due to memory constraints (Section~\ref{sec:rq2}). Error bars denote $\pm 1$ standard deviation across the 5 cross-validation folds.}
    \label{fig:vertical_aggregated}
\end{figure}

\begin{figure}[htbp]
    \centering
    \includegraphics[width=\textwidth]{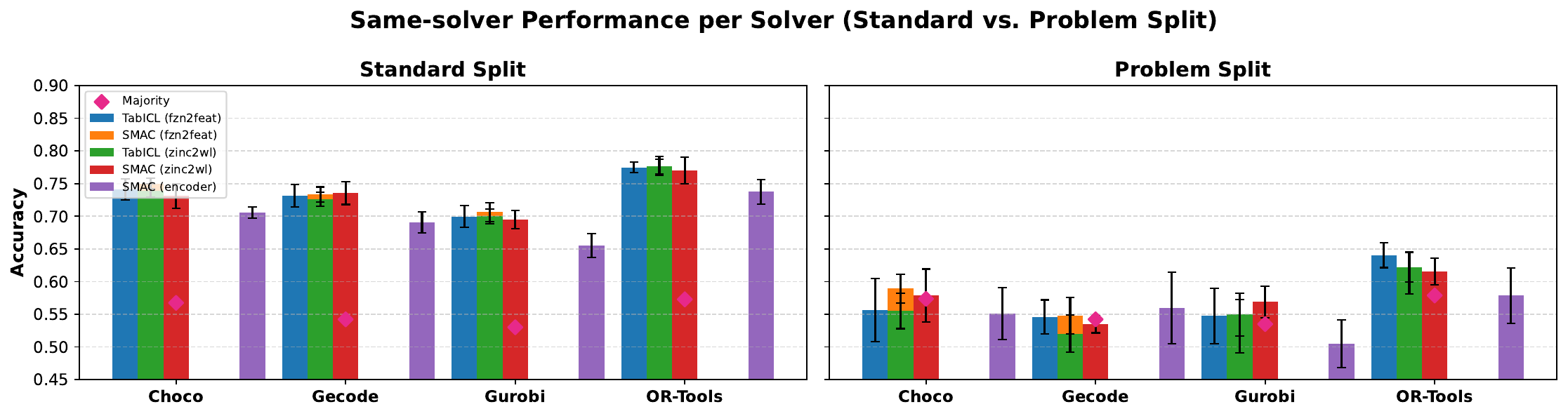}
    \caption{Detailed prediction accuracy for same-solver data augmentation broken down by the specific base solver (Choco, Gecode, Gurobi, OR-Tools). Error bars denote $\pm 1$ standard deviation across the 5 cross-validation folds.}
    \label{fig:vertical_per_solver}
\end{figure}

Figure~\ref{fig:single_aggregated} and Figure~\ref{fig:single_per_dataset} display the aggregated and per-dataset classification performance when models are trained on single solver configurations. Figure~\ref{fig:horizontal_aggregated} and Figure~\ref{fig:horizontal_per_core} illustrate the results on same-cores data augmentation, aggregating instances by core allocation. Similarly, Figure~\ref{fig:vertical_aggregated} and Figure~\ref{fig:vertical_per_solver} depict the performance outcomes for same-solver data augmentation, which pools data across different hardware configurations for the same solver. Finally, Figure~\ref{fig:classification_vs_regression} contrasts the direct binary classification approach with the derived selection based on the regression of borda differences.

\section{Detailed Speedup Scatter Plots}
\label{sec:detailed_speedup_plots}
This section provides the full-sized, non-aggregated visualisations of the performance improvements (speedup) of the parallel solvers compared to their sequential counterparts for each individual solver and core configuration (2, 4, and 8 cores). These correspond to the detailed individual scatter plots summarised in the main paper.

\begin{figure}[htbp]
    \centering
    \includegraphics[width=\textwidth]{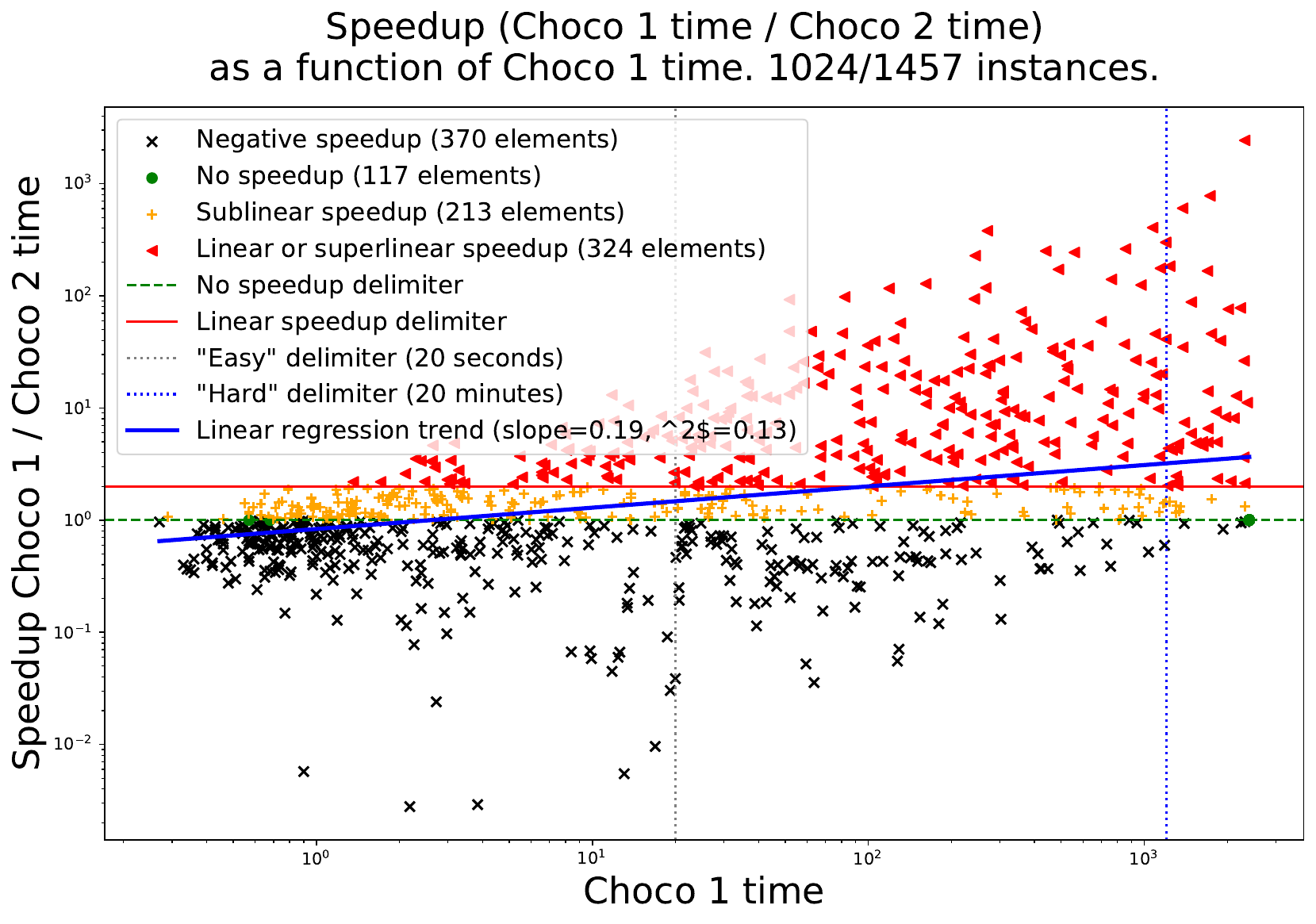}
    \caption{Detailed speedup scatter plot for Choco at 2 cores.}
\end{figure}

\begin{figure}[htbp]
    \centering
    \includegraphics[width=\textwidth]{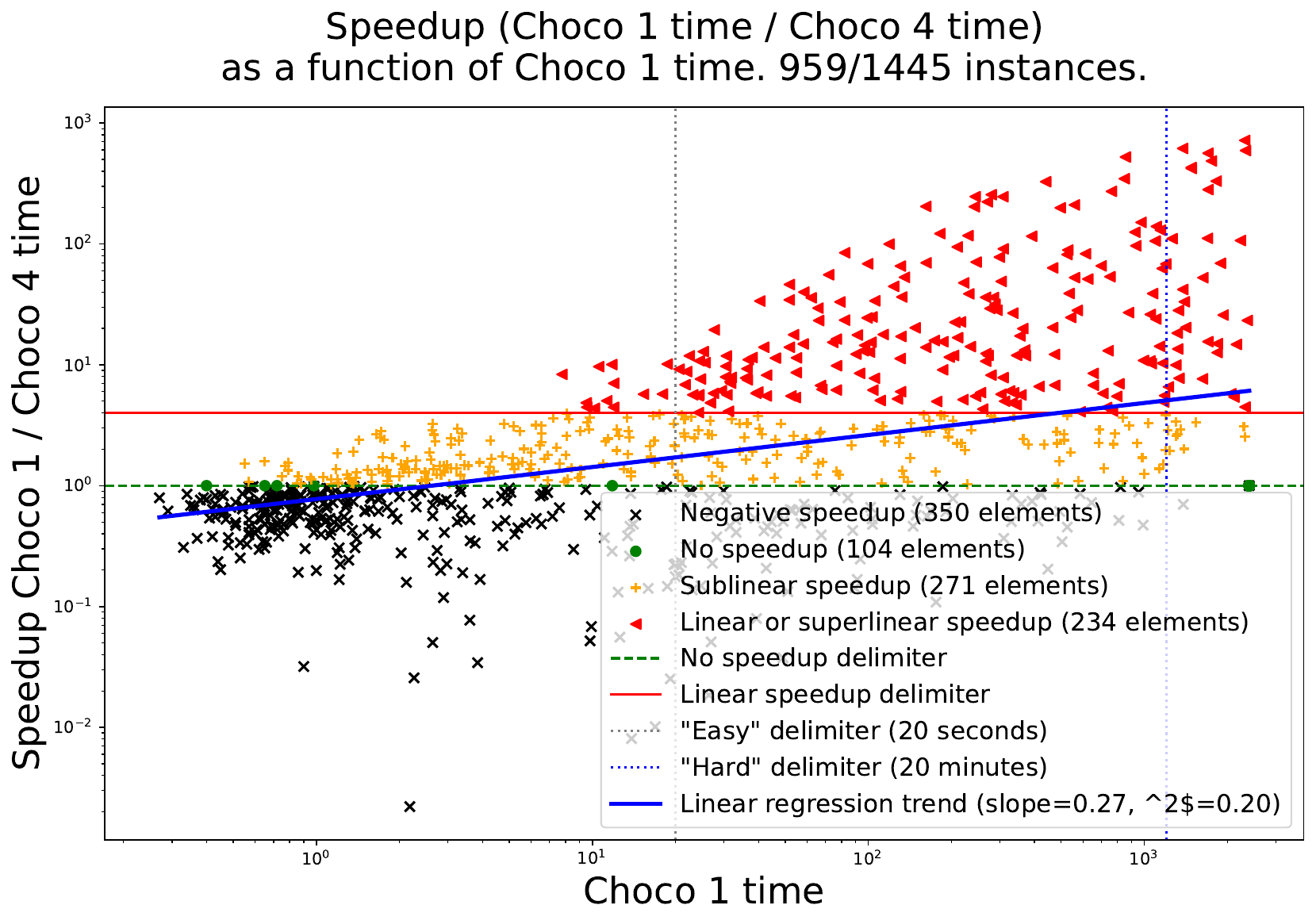}
    \caption{Detailed speedup scatter plot for Choco at 4 cores.}
\end{figure}

\begin{figure}[htbp]
    \centering
    \includegraphics[width=\textwidth]{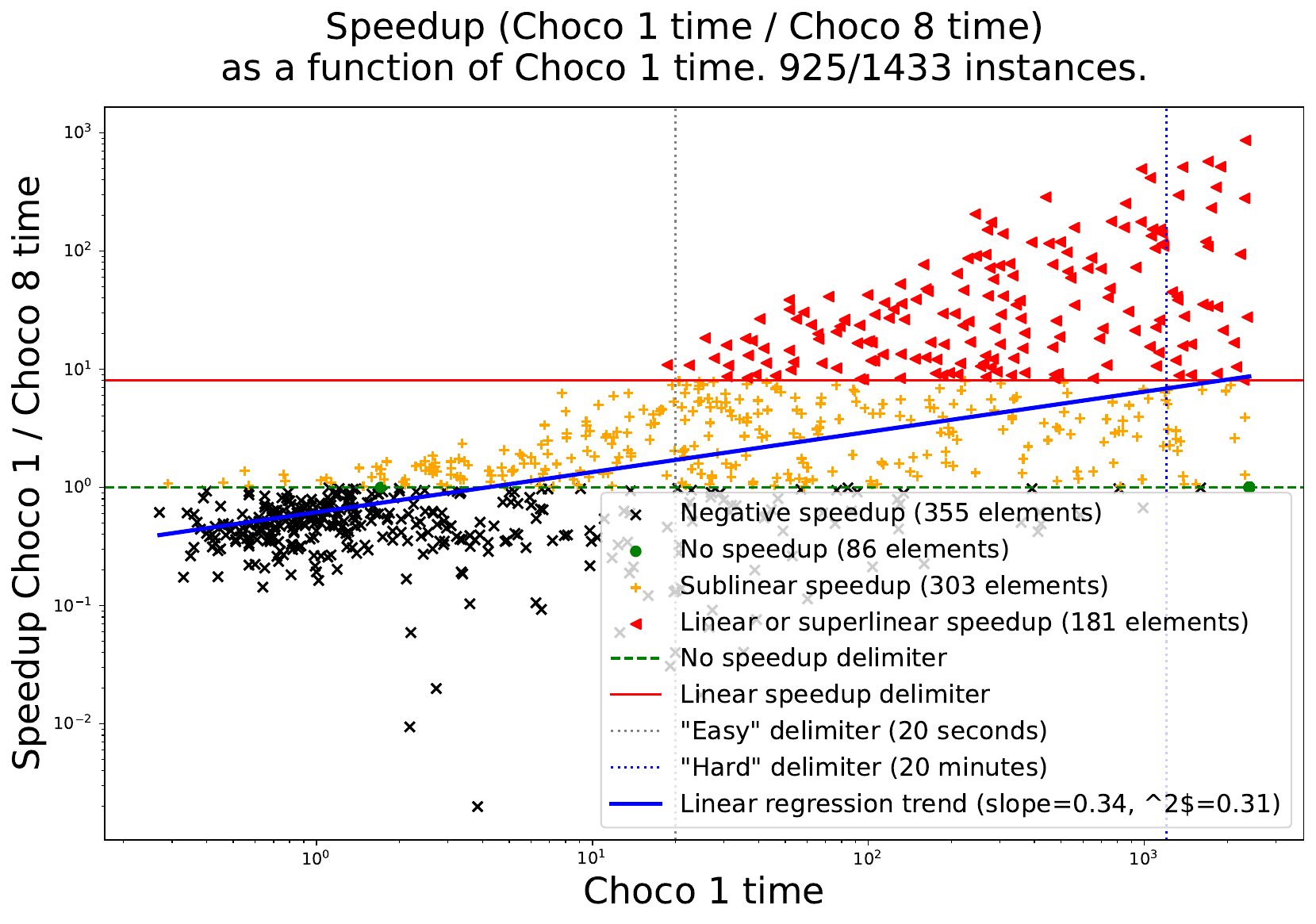}
    \caption{Detailed speedup scatter plot for Choco at 8 cores.}
\end{figure}

\begin{figure}[htbp]
    \centering
    \includegraphics[width=\textwidth]{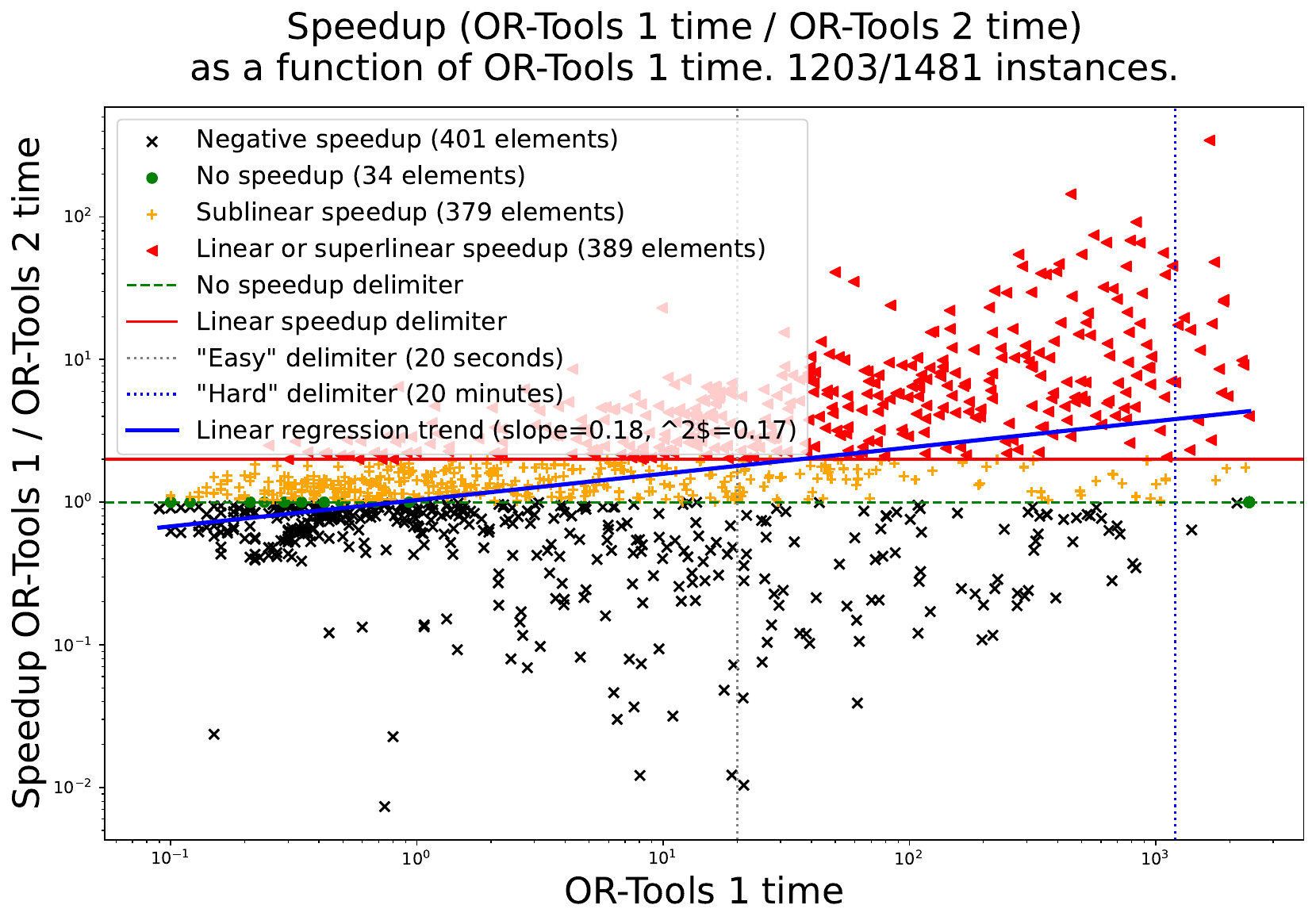}
    \caption{Detailed speedup scatter plot for OR-Tools at 2 cores.}
\end{figure}

\begin{figure}[htbp]
    \centering
    \includegraphics[width=\textwidth]{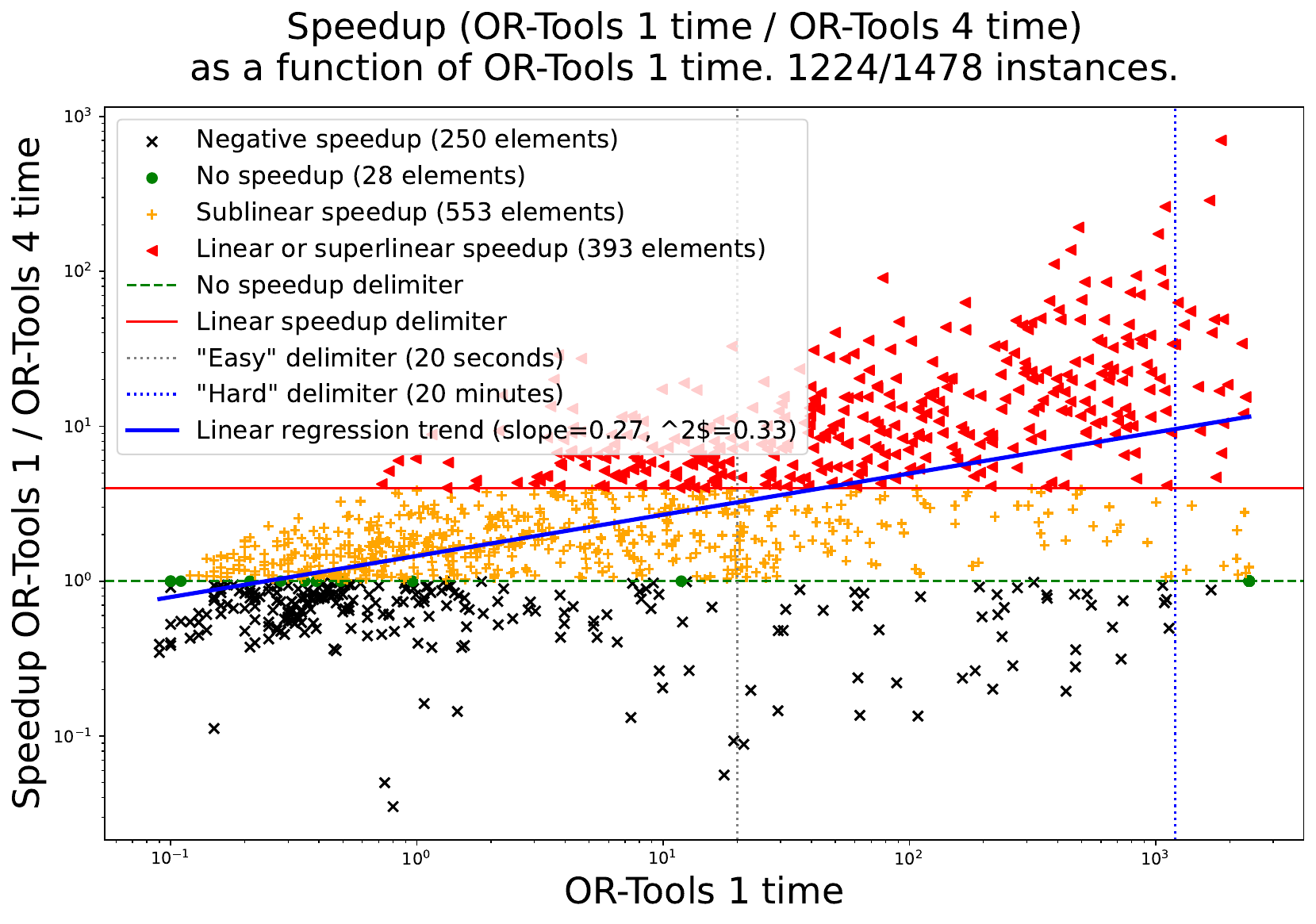}
    \caption{Detailed speedup scatter plot for OR-Tools at 4 cores.}
\end{figure}

\begin{figure}[htbp]
    \centering
    \includegraphics[width=\textwidth]{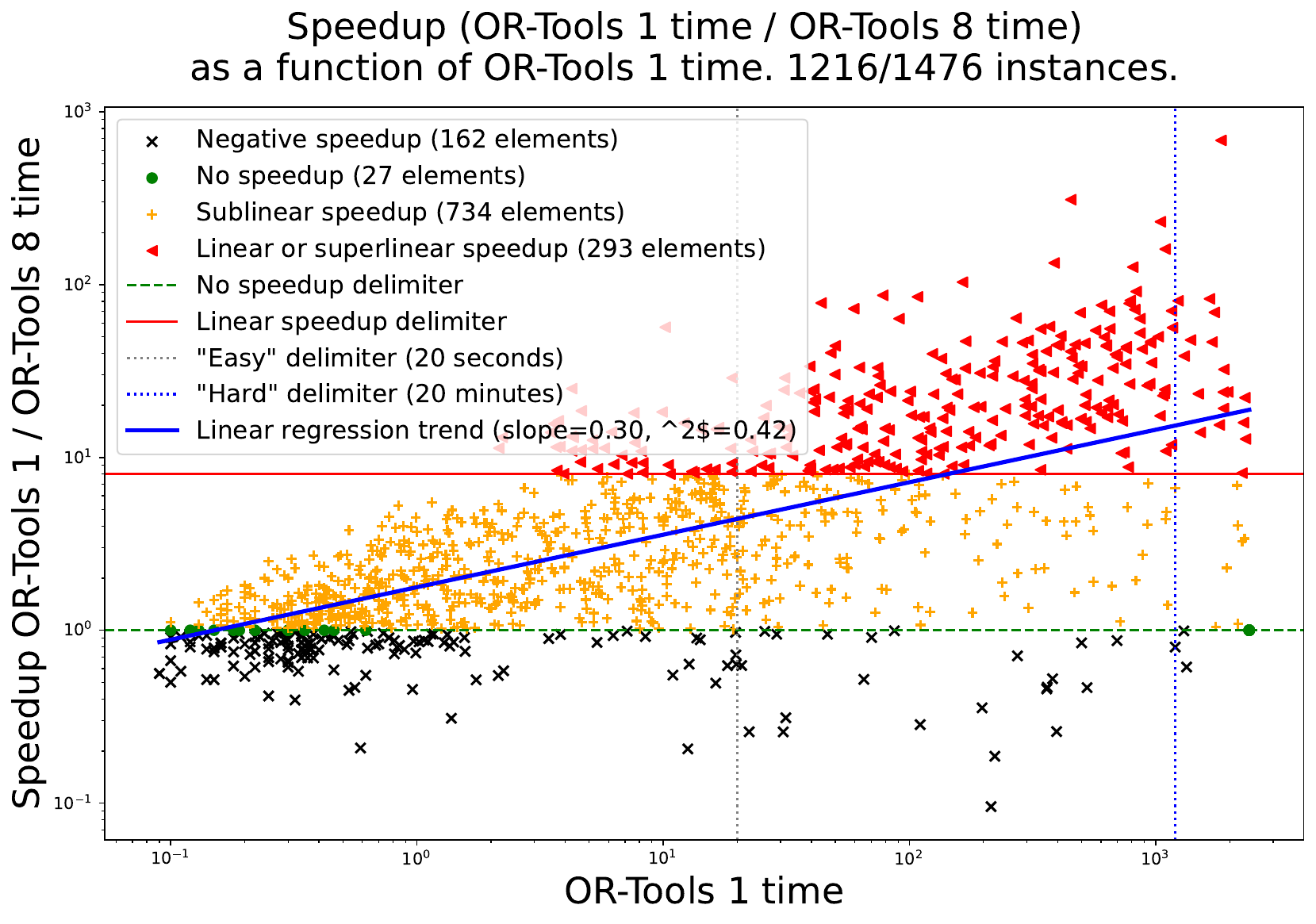}
    \caption{Detailed speedup scatter plot for OR-Tools at 8 cores.}
\end{figure}

\begin{figure}[htbp]
    \centering
    \includegraphics[width=\textwidth]{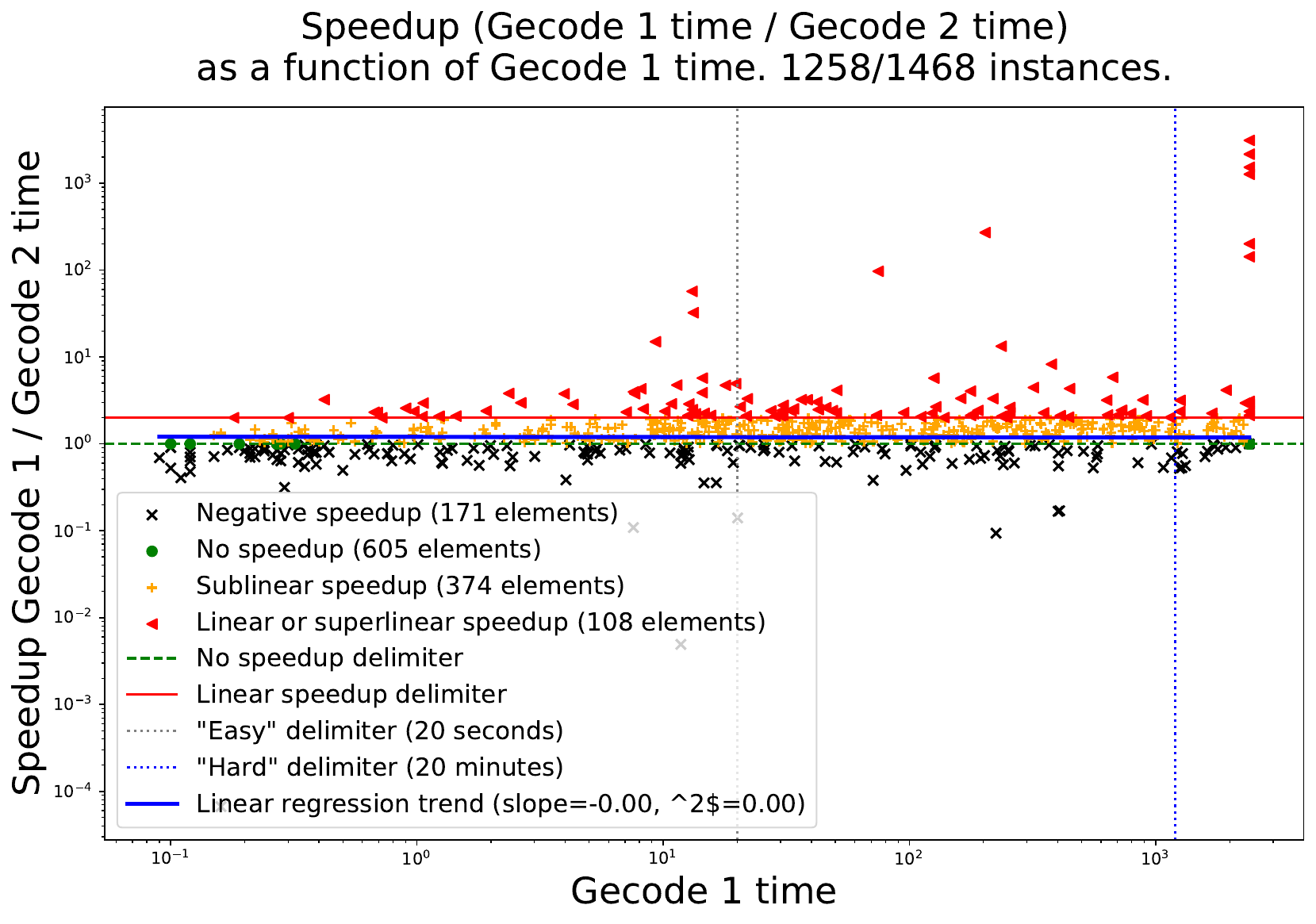}
    \caption{Detailed speedup scatter plot for Gecode at 2 cores.}
\end{figure}

\begin{figure}[htbp]
    \centering
    \includegraphics[width=\textwidth]{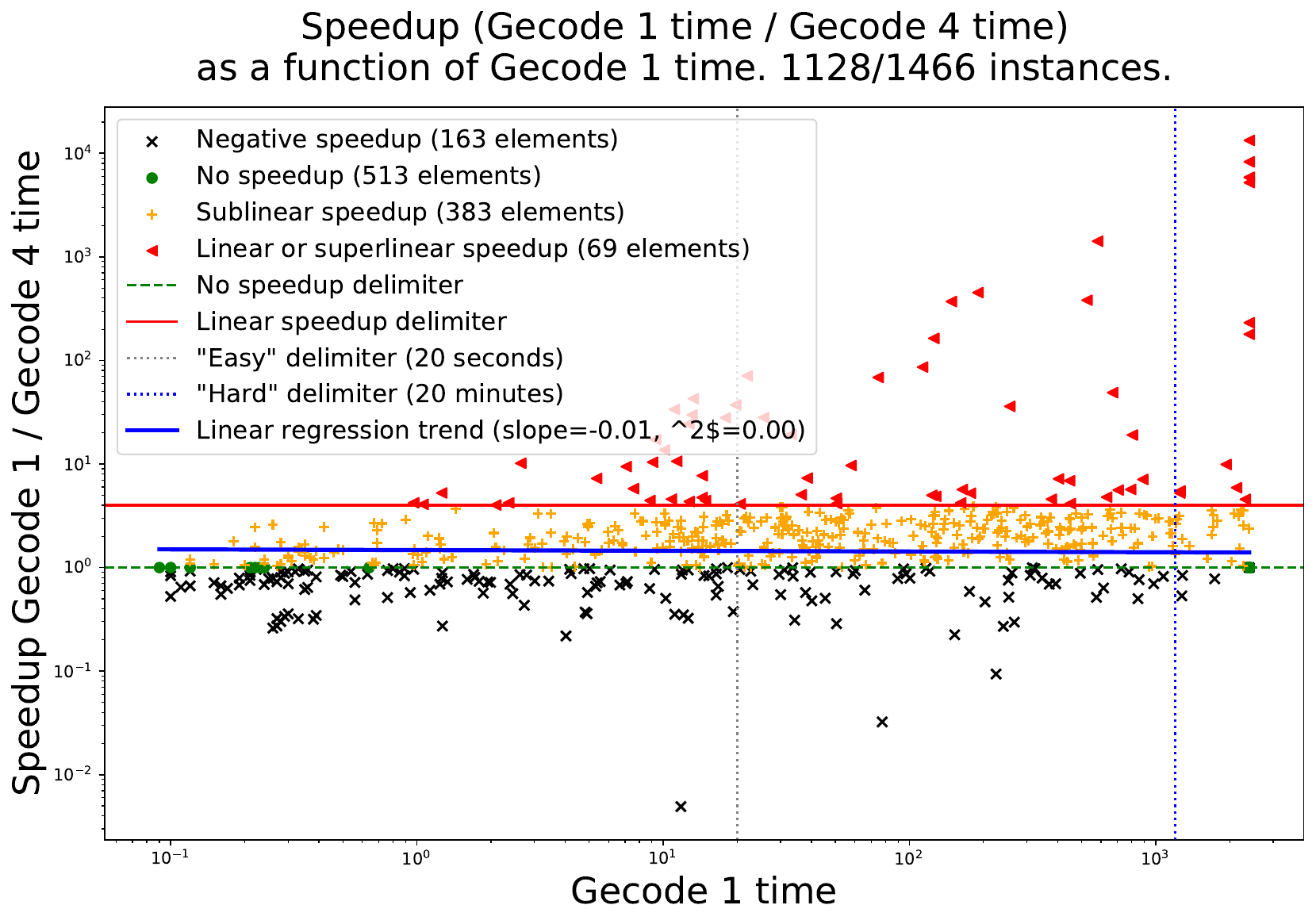}
    \caption{Detailed speedup scatter plot for Gecode at 4 cores.}
\end{figure}

\begin{figure}[htbp]
    \centering
    \includegraphics[width=\textwidth]{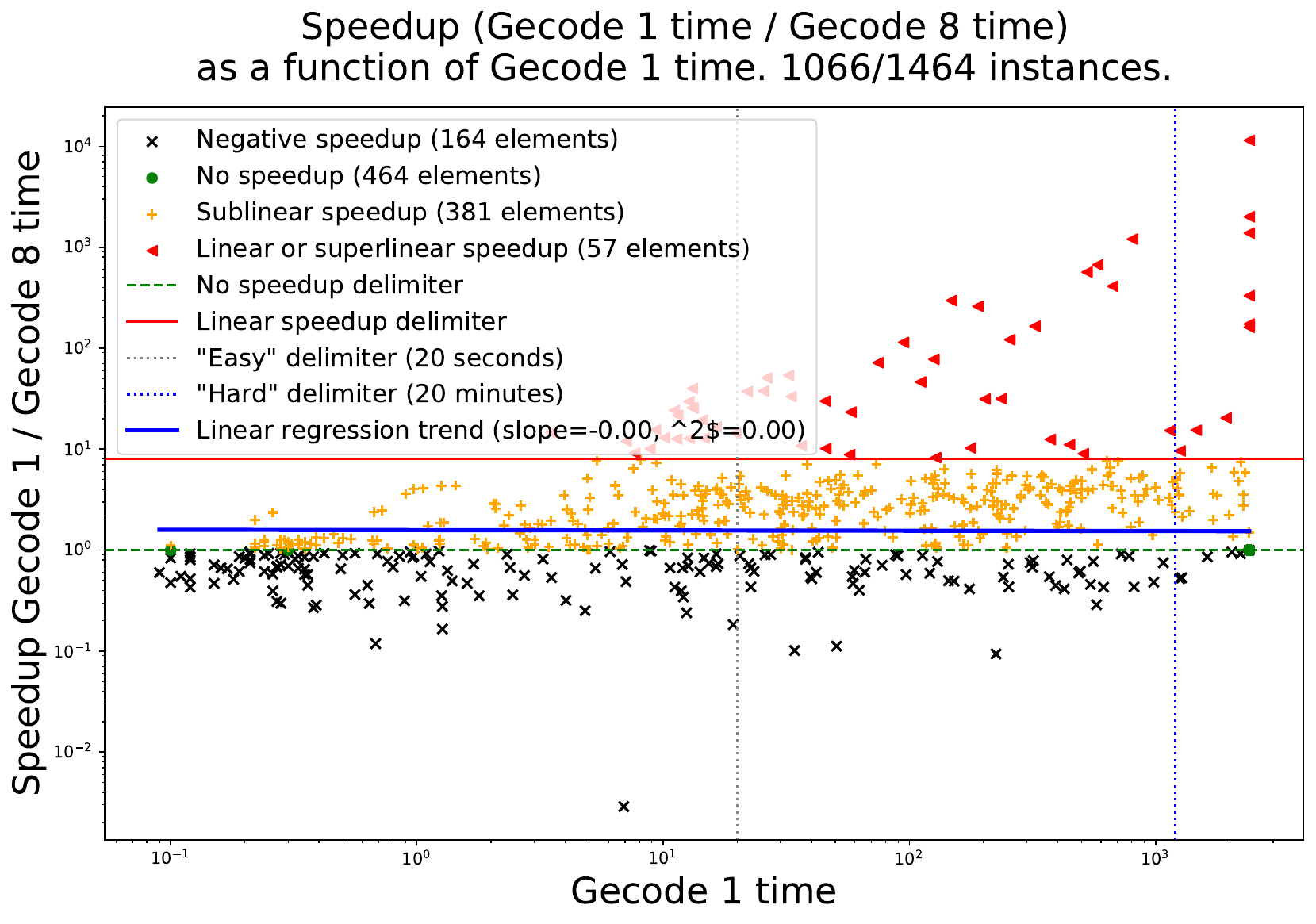}
    \caption{Detailed speedup scatter plot for Gecode at 8 cores.}
\end{figure}

\begin{figure}[htbp]
    \centering
    \includegraphics[width=\textwidth]{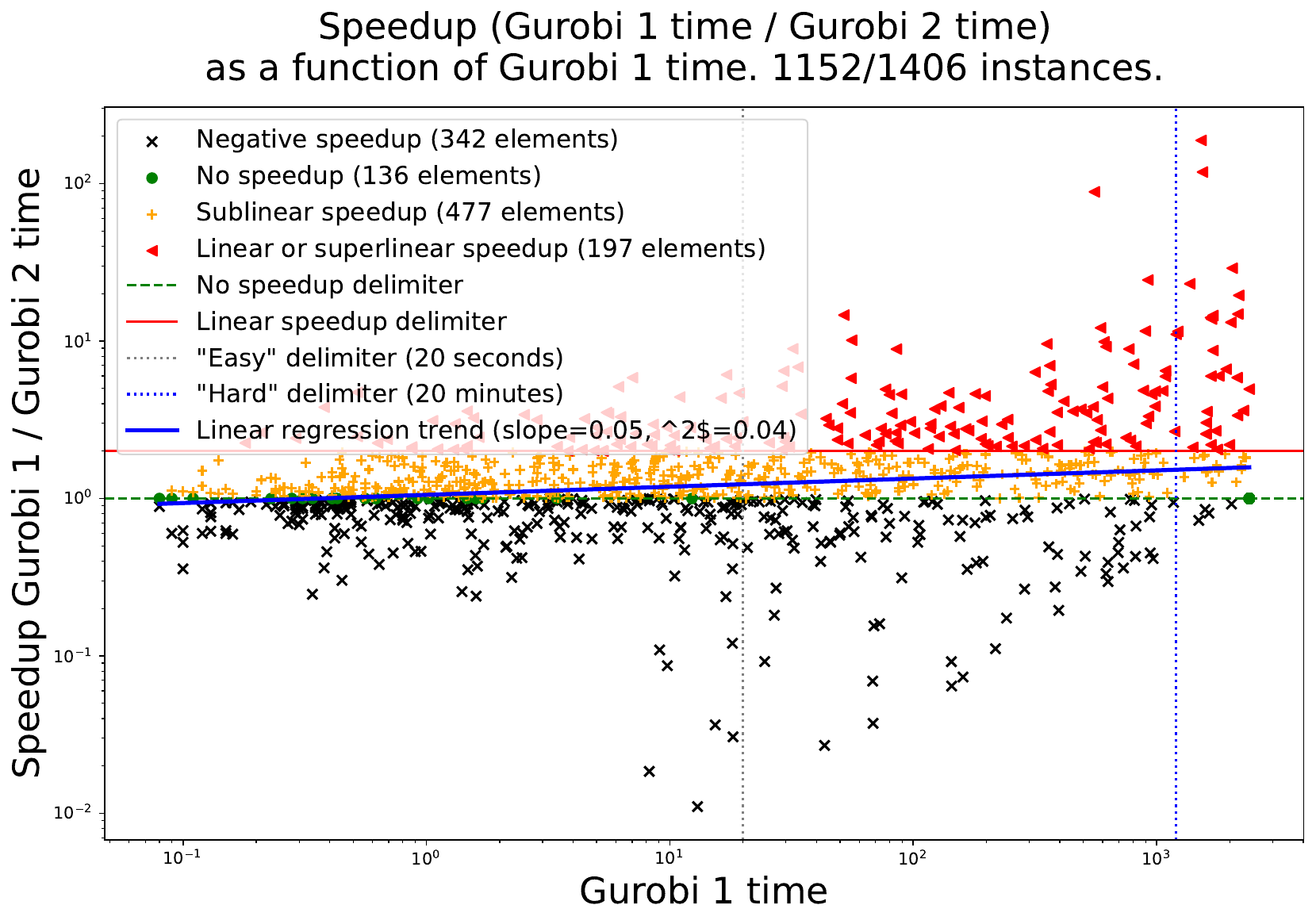}
    \caption{Detailed speedup scatter plot for Gurobi at 2 cores.}
\end{figure}

\begin{figure}[htbp]
    \centering
    \includegraphics[width=\textwidth]{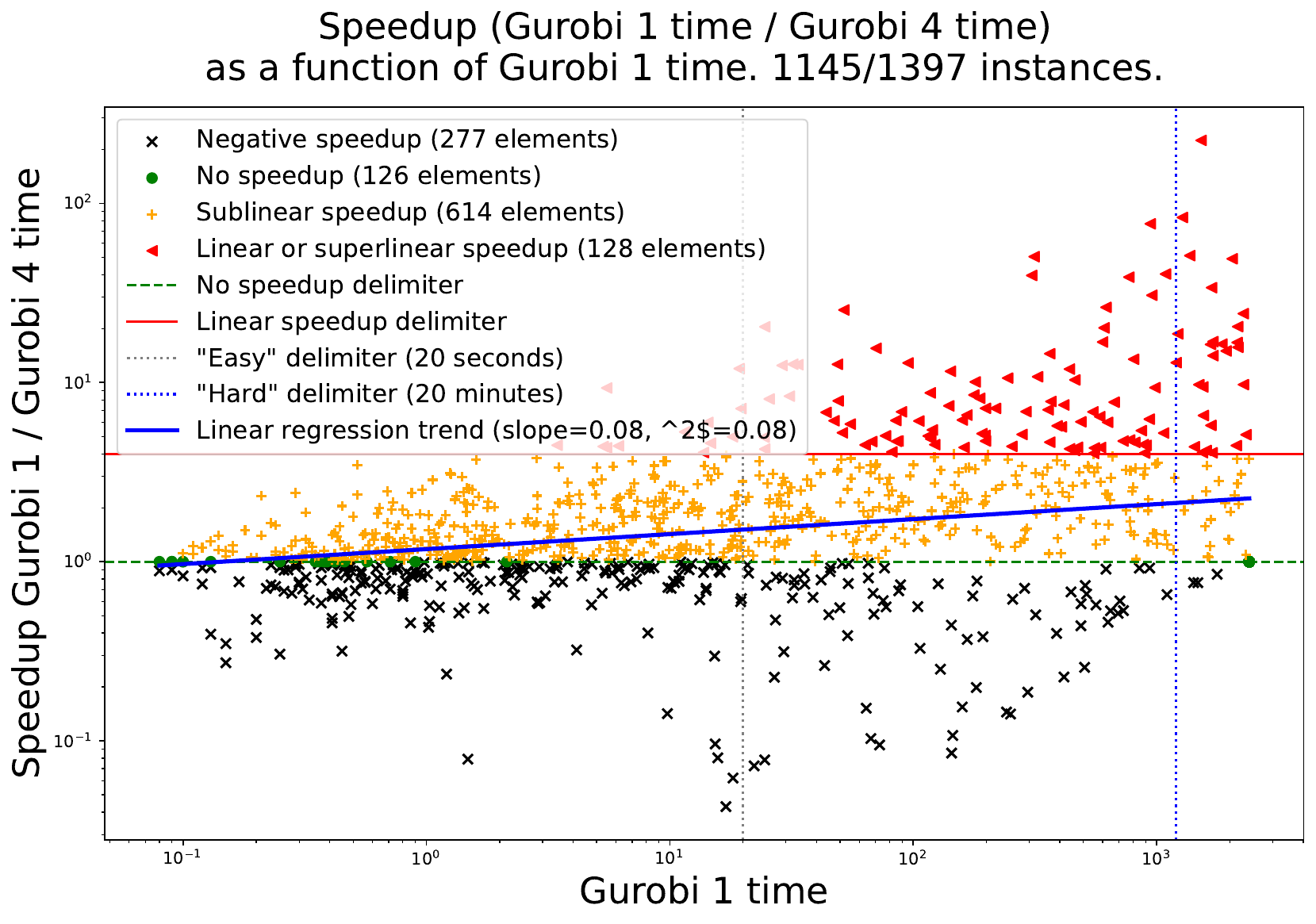}
    \caption{Detailed speedup scatter plot for Gurobi at 4 cores.}
\end{figure}

\begin{figure}[htbp]
    \centering
    \includegraphics[width=\textwidth]{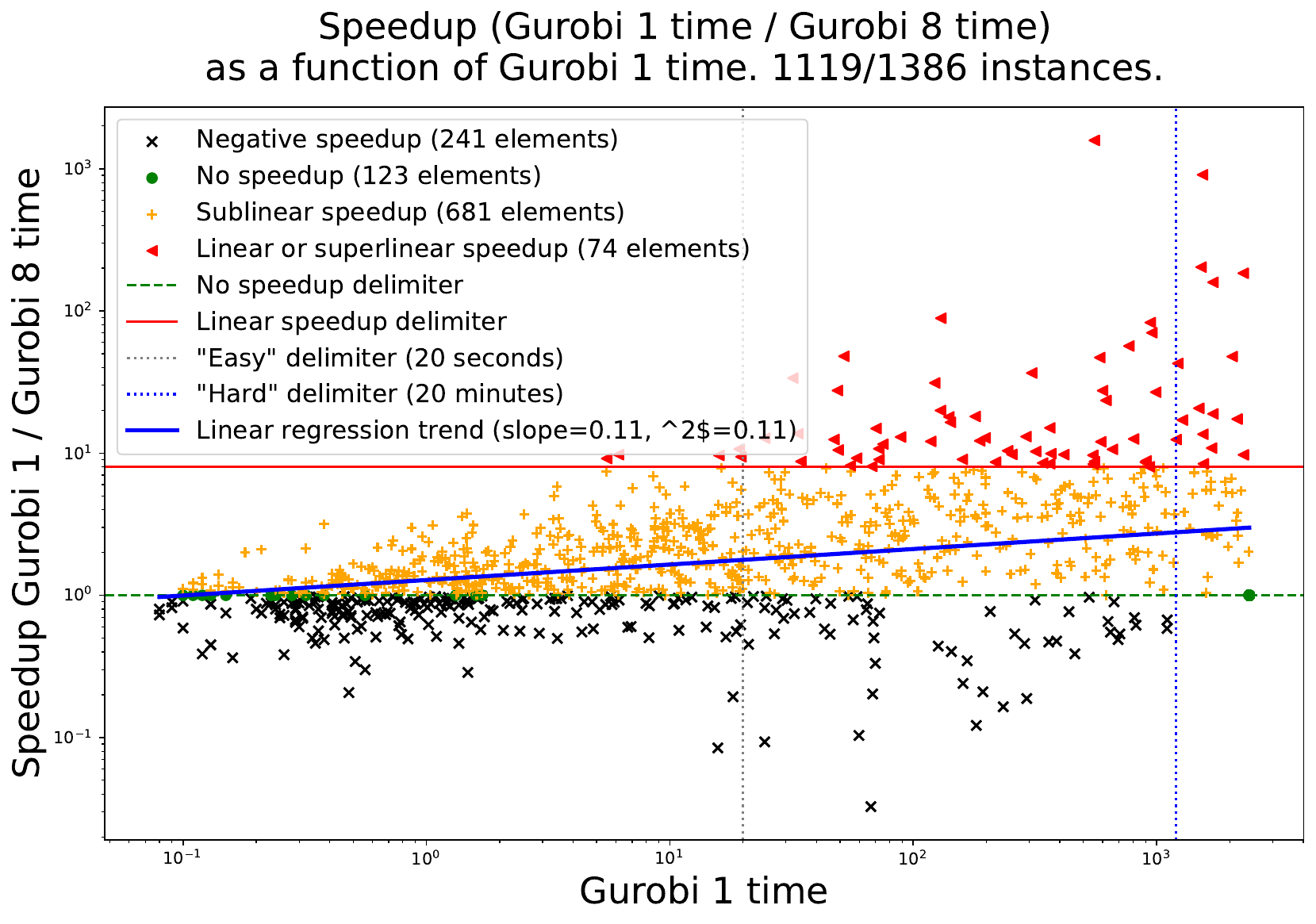}
    \caption{Detailed speedup scatter plot for Gurobi at 8 cores.}
\end{figure}

\section{Detailed Baseline Comparison}
\label{sec:detailed_baseline_comparison}

Table~\ref{tab:baseline_comparison_detailed} presents the fine-grained results comparing each machine learning configuration (SMAC and TabICL, across different feature representations) against both the LOO Consistency baseline and the Hybrid Oracle baseline on the standard split. This table provides the detailed breakdown that is summarised in Table~\ref{tab:baseline_comparison} of the main paper.

\begin{table}[htbp]
\centering
\caption{Detailed comparison of ML models against the LOO Consistency and Hybrid Oracle baselines (Standard Split). For each configuration, we report the fraction of datasets where the ML model significantly outperforms the baseline (Nadeau and Bengio's test, $p < 0.05$), the average Cohen's Kappa ($\kappa$), and the average Jaccard Index of positive parallel speedup predictions.}
\label{tab:baseline_comparison_detailed}
\resizebox{\textwidth}{!}{%
\begin{tabular}{lll|ccc|ccc}
\toprule
\multirow{2}{*}{\textbf{Regime}} & \multirow{2}{*}{\textbf{Features}} & \multirow{2}{*}{\textbf{Model}} & \multicolumn{3}{c|}{\textbf{vs. LOO Consistency Baseline}} & \multicolumn{3}{c}{\textbf{vs. Hybrid Oracle Baseline}} \\
\cmidrule(lr){4-6} \cmidrule(l){7-9}
& & & \textbf{Signif. Wins} & \textbf{$\kappa$} & \textbf{Jaccard} & \textbf{Signif. Wins} & \textbf{$\kappa$} & \textbf{Jaccard} \\
\midrule
\multirow{5}{*}{Single} & \texttt{fzn2feat} & SMAC & 8 / 12 (66.7\%) & 0.475 & 0.584 & 4 / 12 (33.3\%) & 0.500 & 0.665 \\
 & \texttt{fzn2feat} & TabICL & 9 / 12 (75.0\%) & 0.510 & 0.610 & 8 / 12 (66.7\%) & 0.541 & 0.693 \\
 & \texttt{zinc2wl} & SMAC & 5 / 12 (41.7\%) & 0.496 & 0.597 & 4 / 12 (33.3\%) & 0.519 & 0.677 \\
 & \texttt{zinc2wl} & TabICL & 10 / 12 (83.3\%) & 0.534 & 0.624 & 5 / 12 (41.7\%) & 0.560 & 0.701 \\
 & \texttt{encoder} & SMAC & 3 / 12 (25.0\%) & 0.448 & 0.568 & 0 / 12 (0.0\%) & 0.461 & 0.643 \\
\midrule
\multirow{5}{*}{same-cores} & \texttt{fzn2feat} & SMAC & 1 / 3 (33.3\%) & 0.356 & 0.556 & 2 / 3 (66.7\%) & 0.308 & 0.594 \\
 & \texttt{fzn2feat} & TabICL & 1 / 3 (33.3\%) & 0.473 & 0.629 & 2 / 3 (66.7\%) & 0.416 & 0.656 \\
 & \texttt{zinc2wl} & SMAC & 1 / 3 (33.3\%) & 0.369 & 0.559 & 0 / 3 (0.0\%) & 0.320 & 0.595 \\
 & \texttt{zinc2wl} & TabICL & 1 / 3 (33.3\%) & 0.490 & 0.637 & 3 / 3 (100.0\%) & 0.435 & 0.664 \\
 & \texttt{encoder} & SMAC & 0 / 3 (0.0\%) & 0.350 & 0.555 & 0 / 3 (0.0\%) & 0.292 & 0.589 \\
\midrule
\multirow{5}{*}{same-solver} & \texttt{fzn2feat} & SMAC & 1 / 4 (25.0\%) & 0.556 & 0.664 & 1 / 4 (25.0\%) & 0.536 & 0.693 \\
 & \texttt{fzn2feat} & TabICL & 1 / 4 (25.0\%) & 0.532 & 0.647 & 1 / 4 (25.0\%) & 0.511 & 0.677 \\
 & \texttt{zinc2wl} & SMAC & 1 / 4 (25.0\%) & 0.574 & 0.674 & 1 / 4 (25.0\%) & 0.548 & 0.700 \\
 & \texttt{zinc2wl} & TabICL & 1 / 4 (25.0\%) & 0.544 & 0.656 & 1 / 4 (25.0\%) & 0.526 & 0.686 \\
 & \texttt{encoder} & SMAC & 0 / 4 (0.0\%) & 0.512 & 0.636 & 0 / 4 (0.0\%) & 0.488 & 0.664 \\
\bottomrule
\end{tabular}%
}
\end{table}

\section{Three-Way Classification Ablation Study}\label{sec:three_way_ablation}

In the binary classification formulations evaluated throughout this paper, every instance is strictly partitioned into parallel-preferred ($y=1$) or sequential-preferred ($y=0$), forcing marginal differences or ties into binary labels. To test whether isolating borderline instances improves model robustness, we conducted an ablation study with a three-way formulation based on the Borda score difference $\Delta s = \text{score}_{\text{parallel}} - \text{score}_{\text{sequential}}$:
\begin{itemize}
    \item Class $-1$: $\Delta s < -0.1$ (sequential clearly superior),
    \item Class $0$: $-0.1 \le \Delta s \le 0.1$ (tie / negligible margin),
    \item Class $1$: $\Delta s > 0.1$ (parallel clearly superior).
\end{itemize}
To evaluate directly against the binary baselines, the model's test predictions are collapsed by grouping classes $-1$ and $0$ into bucket $0$, leaving class $1$ as bucket $1$. We evaluated this approach across all 380 combinations of feature representations (\texttt{fzn2feat}, \texttt{zinc2wl}), evaluation regimes (Single, Same-cores, Same-solver), splitting strategies (Problem Split and Standard Split), and 5-fold cross-validation runs using TabICL. We decided to limit the ablation study to TabICL since it performed in line with SMAC models without requiring retraining.

Table~\ref{tab:three_way_ablation} reports the comparative performance between the binary baseline and the collapsed three-way model across regimes and feature representations. Statistical significance per experimental configuration is tested using the Nadeau and Bengio corrected resampled $t$-test~\cite{nadeau1999inference} ($\text{correction} = 1/K + n_{\text{test}}/n_{\text{train}} = 1/5 + 1/4 = 0.45$, with $p < 0.05$).

\begin{table}[htbp]
\centering
\small
\caption{Comparison of the binary classification baseline against the collapsed three-way formulation across regimes and feature sets. We report the mean baseline and ablation metrics across the 5 cross-validation folds, the mean difference ($\Delta$), and the number of experimental tasks with statistically significant gains according to the Nadeau and Bengio corrected resampled $t$-test ($p < 0.05$).}
\label{tab:three_way_ablation}
\resizebox{\textwidth}{!}{%
\begin{tabular}{@{}llccccccc@{}}
\toprule
\textbf{Split / Regime} & \textbf{Features} & \textbf{Tasks} & \textbf{Accuracy} & \textbf{F1 Score} & \textbf{Sig. F1+} & \textbf{Recall} & \textbf{Sig. Rec+} & \textbf{Precision} \\
 & & ($N$) & Base $\to$ Abl ($\Delta$) & Base $\to$ Abl ($\Delta$) & (N-B) & Base $\to$ Abl ($\Delta$) & (N-B) & Base $\to$ Abl ($\Delta$) \\
\midrule
\multicolumn{9}{@{}l}{\textbf{Problem Split}} \\
Single & \texttt{fzn2feat} & 12 & 0.596 $\to$ 0.601 (+0.005) & 0.573 $\to$ 0.612 (+0.038) & 3 / 12 & 0.584 $\to$ 0.693 (+0.109) & 5 / 12 & 0.610 $\to$ 0.605 (-0.006) \\
Single & \texttt{zinc2wl}  & 12 & 0.580 $\to$ 0.586 (+0.007) & 0.556 $\to$ 0.605 (+0.048) & 3 / 12 & 0.568 $\to$ 0.688 (+0.121) & 4 / 12 & 0.600 $\to$ 0.595 (-0.005) \\
Same-cores & \texttt{fzn2feat} & 3 & 0.601 $\to$ 0.584 (-0.018) & 0.565 $\to$ 0.635 (+0.071) & 0 / 3 & 0.564 $\to$ 0.707 (+0.143) & 1 / 3 & 0.621 $\to$ 0.585 (-0.036) \\
Same-cores & \texttt{zinc2wl}  & 3 & 0.573 $\to$ 0.584 (+0.012) & 0.544 $\to$ 0.614 (+0.069) & 0 / 3 & 0.507 $\to$ 0.637 (+0.129) & 0 / 3 & 0.627 $\to$ 0.595 (-0.032) \\
Same-solver & \texttt{fzn2feat} & 4 & 0.559 $\to$ 0.583 (+0.024) & 0.567 $\to$ 0.586 (+0.019) & 1 / 4 & 0.531 $\to$ 0.590 (+0.059) & 2 / 4 & 0.601 $\to$ 0.601 (+0.000) \\
Same-solver & \texttt{zinc2wl}  & 4 & 0.576 $\to$ 0.579 (+0.003) & 0.538 $\to$ 0.595 (+0.057) & 1 / 4 & 0.538 $\to$ 0.655 (+0.117) & 1 / 4 & 0.588 $\to$ 0.582 (-0.005) \\
\cmidrule(l){2-9}
\textit{Problem Split Total} & \textit{All} & \textbf{38} & \textbf{0.583 $\to$ 0.589 (+0.006)} & \textbf{0.561 $\to$ 0.607 (+0.046)} & \textbf{8 / 38} & \textbf{0.561 $\to$ 0.673 (+0.112)} & \textbf{13 / 38} & \textbf{0.606 $\to$ 0.597 (-0.009)} \\
\midrule
\multicolumn{9}{@{}l}{\textbf{Standard Split}} \\
Single & \texttt{fzn2feat} & 12 & 0.730 $\to$ 0.724 (-0.006) & 0.744 $\to$ 0.748 (+0.004) & 1 / 12 & 0.767 $\to$ 0.800 (+0.033) & 5 / 12 & 0.726 $\to$ 0.706 (-0.020) \\
Single & \texttt{zinc2wl}  & 12 & 0.728 $\to$ 0.722 (-0.006) & 0.740 $\to$ 0.742 (+0.002) & 0 / 12 & 0.763 $\to$ 0.797 (+0.034) & 6 / 12 & 0.723 $\to$ 0.702 (-0.021) \\
Same-cores & \texttt{fzn2feat} & 3 & 0.744 $\to$ 0.734 (-0.010) & 0.757 $\to$ 0.759 (+0.002) & 0 / 3 & 0.771 $\to$ 0.812 (+0.041) & 0 / 3 & 0.748 $\to$ 0.715 (-0.033) \\
Same-cores & \texttt{zinc2wl}  & 3 & 0.737 $\to$ 0.726 (-0.012) & 0.754 $\to$ 0.757 (+0.003) & 0 / 3 & 0.781 $\to$ 0.820 (+0.039) & 0 / 3 & 0.731 $\to$ 0.703 (-0.028) \\
Same-solver & \texttt{fzn2feat} & 4 & 0.742 $\to$ 0.744 (+0.002) & 0.763 $\to$ 0.762 (-0.001) & 0 / 4 & 0.783 $\to$ 0.804 (+0.021) & 2 / 4 & 0.746 $\to$ 0.727 (-0.019) \\
Same-solver & \texttt{zinc2wl}  & 4 & 0.730 $\to$ 0.721 (-0.008) & 0.744 $\to$ 0.754 (+0.010) & 0 / 4 & 0.762 $\to$ 0.798 (+0.036) & 1 / 4 & 0.728 $\to$ 0.715 (-0.013) \\
\cmidrule(l){2-9}
\textit{Standard Split Total} & \textit{All} & \textbf{38} & \textbf{0.733 $\to$ 0.726 (-0.006)} & \textbf{0.747 $\to$ 0.750 (+0.003)} & \textbf{1 / 38} & \textbf{0.768 $\to$ 0.802 (+0.034)} & \textbf{14 / 38} & \textbf{0.729 $\to$ 0.709 (-0.021)} \\
\bottomrule
\end{tabular}%
}
\end{table}

\paragraph*{Discussion of Recall Gains and Class Aggregation Dynamics.}
As highlighted by the results, the collapsed three-way formulation produces gains in Recall on the positive (parallel-preferred) class, rising on average by $+11.25\%$ on the Problem Split (from $56.09\%$ to $67.33\%$, with $13/38$ tasks showing statistically significant gains under the Nadeau-Bengio test) and by $+3.41\%$ on the Standard Split (from $76.81\%$ to $80.22\%$, with $14/38$ statistically significant tasks). However, since the accuracy is the same, it simply means the models are being more conservative in predicting the parallelisation improvements without actually improving the overall performance showing that this strategy would not significantly improve the performance in practice.

\end{document}